%% file: paper.tex
\documentclass[journal]{IEEEtran}
\IEEEoverridecommandlockouts
\usepackage{cite}
\usepackage{tikz}
\usepackage{amsmath,amssymb,amsfonts}
\usepackage{algorithm}
\usepackage{algpseudocode}
\usepackage{graphicx}
\usepackage{psfrag}
\graphicspath{{./images/}}
\DeclareGraphicsExtensions{.pdf,.jpeg,.png}
\usepackage{textcomp}
\usepackage{xcolor}

\newcommand{\Hermitian}{\mathrm{H}}

\newcommand{\be}{\begin{equation}}
\newcommand{\ee}{\end{equation}}
\newcommand{\bse}{\begin{subequations}}
\newcommand{\ese}{\end{subequations}}
\newcommand{\bea}{\begin{eqnarray}}
\newcommand{\eea}{\end{eqnarray}}

\newcommand{\sinc}{\mbox{sinc}}

\newcounter{tempEquationCounter}
\newcounter{thisEquationNumber}
\makeatletter
\newcommand\fs@spaceruled{\def\@fs@cfont{\bfseries}\let\@fs@capt\floatc@ruled
  \def\@fs@pre{\vspace{0.5\baselineskip}\hrule height.8pt depth0pt \kern2pt}%
  \def\@fs@post{\kern2pt\hrule\relax}%
  \def\@fs@mid{\kern2pt\hrule\kern2pt}%
  \let\@fs@iftopcapt\iftrue}
\makeatother
\begin{document}

\title{Channel Parameter Estimation for Multiuser MIMO-OTFS: Toward Grid-Independent Regime}

\author{
\IEEEauthorblockN{Hanning Wang, Rong-Rong Chen and Arman Farhang}

\vspace{-0.7cm}

\thanks{Hanning Wang and Arman Farhang are with the Department of Electronic and Electrical Engineering,
Trinity College Dublin, D02 PN40 Dublin, Ireland (e-mail: wangh15@tcd.ie; arman.farhang@tcd.ie). Rong-Rong Chen is with Department of Electrical and Computer Engineering, University of Utah, Salt Lake City, UT 84112 USA (e-mail: rchen@ece.utah.edu). This publication has emanated from research conducted as part of the MULTIPLY-6G project. MULTIPLY-6G project has received funding from the Smart Networks and Services Joint Undertaking (SNS JU) under the European Union’s Horizon Europe research and innovation programme under Grant Agreement No. 101293106. This research was also supported by Research Ireland under the US-Ireland R\&D Partnership Programme Grant Numbers 21/US/3757 and 24/US/4013, and National Science Foundation under Grants NSF ECCS-2153875, CNS-2229562 and ECCS-2526413. For the purpose of Open Access, the authors have applied a CC BY public copyright license to any Author Accepted Manuscript version arising from this submission.}

}

\maketitle

\begin{abstract}
Channel parameter estimation in multiuser multiple-input multiple-output (MIMO) orthogonal time frequency space (OTFS) systems is challenging, as it requires accurate estimation of multidimensional path parameters and their association with users.
Separating users' pilot signal before estimation can discard useful pilot energy, while multidimensional grid search incurs mismatch for fractional parameters and has a high computational cost.
To address these limitations, we establish a multidimensional channel parameter estimation framework for multiuser MIMO-OTFS using the multiuser pilot with cyclic prefix (MU-PCP) to eliminate the need of user separation.
Within this framework, we propose a fully grid-independent multiuser matrix pencil (MU-MP) method for staged estimation of the users' off-grid angle of arrival (AoA) and delay-Doppler (DD) parameters.
For comparison, we propose MU-W-MUSIC as a generalization of the near-grid-independent weighted multiple signal classification (W-MUSIC) method from single-user, single-antenna systems to multiuser MIMO-OTFS systems.
Both methods avoid separating users' pilots, preserve parameter pairing, associate paths with users through MU-PCP Doppler allocations and estimate path gains via least squares (LS).
We account for intra-symbol Doppler phase variation through Gauss-Newton (GN) refinement and derive the estimation Cramér-Rao lower bounds (CRLBs).
Simulations show that both methods approach these bounds after GN refinement at moderate-to-high signal-to-noise ratios (SNRs).
In this SNR range, we also obtain reliable channel estimation performance with angular-branch and path numbers estimated using the minimum description length (MDL) criterion.
At comparable estimation accuracy, MU-MP requires approximately an order of magnitude fewer complex multiplications than MU-W-MUSIC, while the latter provides higher robustness to noise and imperfect power control.

\end{abstract}
\begin{IEEEkeywords}
Delay-Doppler Signal Processing, Channel Parameter Estimation, Fractional Doppler shifts, Fractional Delays.
\end{IEEEkeywords}

\vspace{-0.7cm}
\section{Introduction}
\input{sections/introduction}

\vspace{-0.1cm}
\section{Multiuser OTFS Uplink}\label{sec:multiuser_otfs_uplink}
\input{sections/Multiuser_OTFS_uplink}

\section{Proposed Multiuser Matrix Pencil Channel Parameter Estimation Technique}\label{sec:proposed_mu_estimation}
\input{sections/proposed_channel_parameter_estimation}

\vspace{-0.2cm}
\section{Generalization of W-MUSIC Channel Estimation to Multiuser and MIMO Systems}
\label{sec:mu_w_music}
\input{sections/generalized_w_music}

\section{Gauss-Newton Based Parameter Refinement}\label{sec:GN_parameter_refinement}
\input{sections/estimation_refinement}

\section{Performance Analysis and CRLB}\label{sec:bounds}
\input{sections/bounds_crlb}

\vspace{-0.2cm}
\section{Complexity Analysis}\label{sec:complexity}
\input{sections/complexity}

\section{Simulation Results} \label{sec:results}
\input{sections/results_proposed}

\vspace{-0.2cm}
\section{Conclusion} \label{sec:conclusion}
\input{sections/conclusion}

\vspace{-9pt}
\bibliographystyle{IEEEtran}
\bibliography{biblio}

\end{document}

%% file: sections/introduction.tex
\IEEEPARstart{O}{rthogonal} time frequency space modulation (OTFS) provides a structured delay-Doppler (DD) representation of doubly selective channels and supports communications in environments with high mobility~\cite{OTFS,wei2021orthogonal,2022otfs}. 
Extending OTFS to multiple-input multiple-output (MIMO) systems is essential as it enables spatial multiplexing and provides diversity gains~\cite{mimootfsdiversity}.
Realizing these gains requires accurate channel estimates~\cite{CSOMP1}, which is the main focus of this work.
In MIMO-OTFS, the channel can be represented as a superposition of a small number of dominant propagation paths in the delay-Doppler-angular (DDA) domain, each characterized by a gain, angle of arrival (AoA), delay and Doppler shift~\cite{channelmodel1,sayeed2004fundamental}.
This representation simplifies channel estimation by expressing the multidimensional channel through a small set of path parameters, which evolve more slowly than the instantaneous channel response in time domain~\cite{OTFSpredictability}.
Furthermore, these parameters describe propagation geometry and motion, linking channel parameter estimation with integrated sensing and communications (ISAC), as a new feature of the sixth generation wireless networks (6G)~\cite{wang2025isacmimosystemsotfs,isacli}.

In the uplink of multiuser MIMO-OTFS, channel estimation faces challenges in handling multiuser interference~\cite{embedpilotcs} and associating estimated path parameters with the corresponding users~\cite{path_association}.
Existing methods typically separate each user's received signal through pilot correlation~\cite{wang2025_csep_mu_mimo_otfs} or filtering~\cite{mu_pcp} and then estimate their channels independently. However, user separation step can discard useful pilot information and/or increase multiuser interference\cite{pilot_contamination}.
As discussed in~\cite{Daei2025OneTM}, multiuser fusion,~i.e.,~jointly processing all users' signals, can provide diverse observations and enhance sensing performance.
These considerations motivate us to jointly estimate all users' channel parameters without the need of user separation.

In addition to handling multiuser interference, conventional DD channel estimation methods face errors caused by parameter discretization.
Popular channel estimation approaches, including threshold-based methods~\cite{embedpilotcs}, correlation-based estimators~\cite{grid_correlation} and compressed sensing (CS) methods, e.~g., orthogonal matching pursuit (OMP)~\cite{CSOMP1,4domp}, all heavily rely on grid search.
These methods conduct parameter estimation based on a predefined grid with a finite resolution. However, physical delays and Doppler shifts that fall between grid points, known as fractional shifts, cause basis mismatch and leakage that severely degrade the estimation performance~\cite{interferencecancellation}.
Channel estimation techniques based on windowed dictionary design in OMP~\cite{DA_OMP} and basis expansion model (BEM)~\cite{bempilot} only consider leakage caused by fractional Doppler shifts, as they assume integer delay shifts.
Grid evolution and sparse Bayesian learning (SBL)-based methods can reduce mismatch for both fractional delays and Doppler shifts~\cite{shan2024off_grid_evo,SBL2022}. Nevertheless, their dictionary size depends on grid resolution and finer grids increase both computational cost and coherence between neighboring dictionary columns~\cite{single_snap_music}.
These limitations motivate us to pursue a grid-independent solution for multidimensional channel parameter estimation across the angular, delay and Doppler dimensions.

Matrix pencil (MP)-based methods provide an alternative solution for parameter estimation without performing a grid search~\cite{mp1995og}.
These methods exploit the phase relationship between samples and cast parameter estimation into a generalized eigenvalue problem.
The MP method has been applied to 1D and 2D parameter estimation~\cite{mp1995og,mp_integer_delay,2d_mp_toa_aoa} and has proved to be a computationally efficient super-resolution technique~\cite{mp_svd}. 
Weighted multiple signal classification (W-MUSIC) is another super-resolution technique that estimates parameters through polynomial rooting~\cite{og_w_r_music}.
W-MUSIC uses spectral sampling to approximate the polynomial coefficients, reducing computational cost and achieving near-grid-independent channel parameter estimation \cite{weighted_music_delay_Doppler_journal}. However, these super-resolution techniques have only been studied in single-user scenarios and their extension to multiuser interference remains unexplored.

To address the above research gaps, in this paper, 
we propose a fully grid-independent multiuser MP (MU-MP) technique for joint angle, delay and Doppler parameter estimation in MIMO-OTFS uplink\footnote{A minor part of this work has been accepted for presentation in IEEE Globecom 2026~\cite{wang2026multiuserotfschannelparameter}}. We adopt the multiuser pilot with cyclic prefix (MU-PCP)\cite{mu_pcp}, which assigns each user's pilot a distinct Doppler index, allowing estimated paths to be associated with users according to their allocated Doppler regions.
 With MU-PCP, the received signal model forms a 2D temporal exponential structure determined by delay and Doppler.
In MIMO systems, the receive array produces an AoA-dependent spatial exponential response that is separable from the temporal response.
Together, these responses provide a multidimensional structure that we exploit in MU-MP to estimate the parameters with low computational complexity.
We first formulate a spatial MP for AoA estimation and separate the receive signal into different angular branches.
Within each branch, we construct a block-Hankel matrix from the received MU-PCP pilot to form a DD pencil.
We jointly estimate the users' Doppler shifts from this pencil and recover the corresponding delays through Doppler subspace projection.

\begin{figure}
    \centering
    \includegraphics[width=0.85\linewidth]{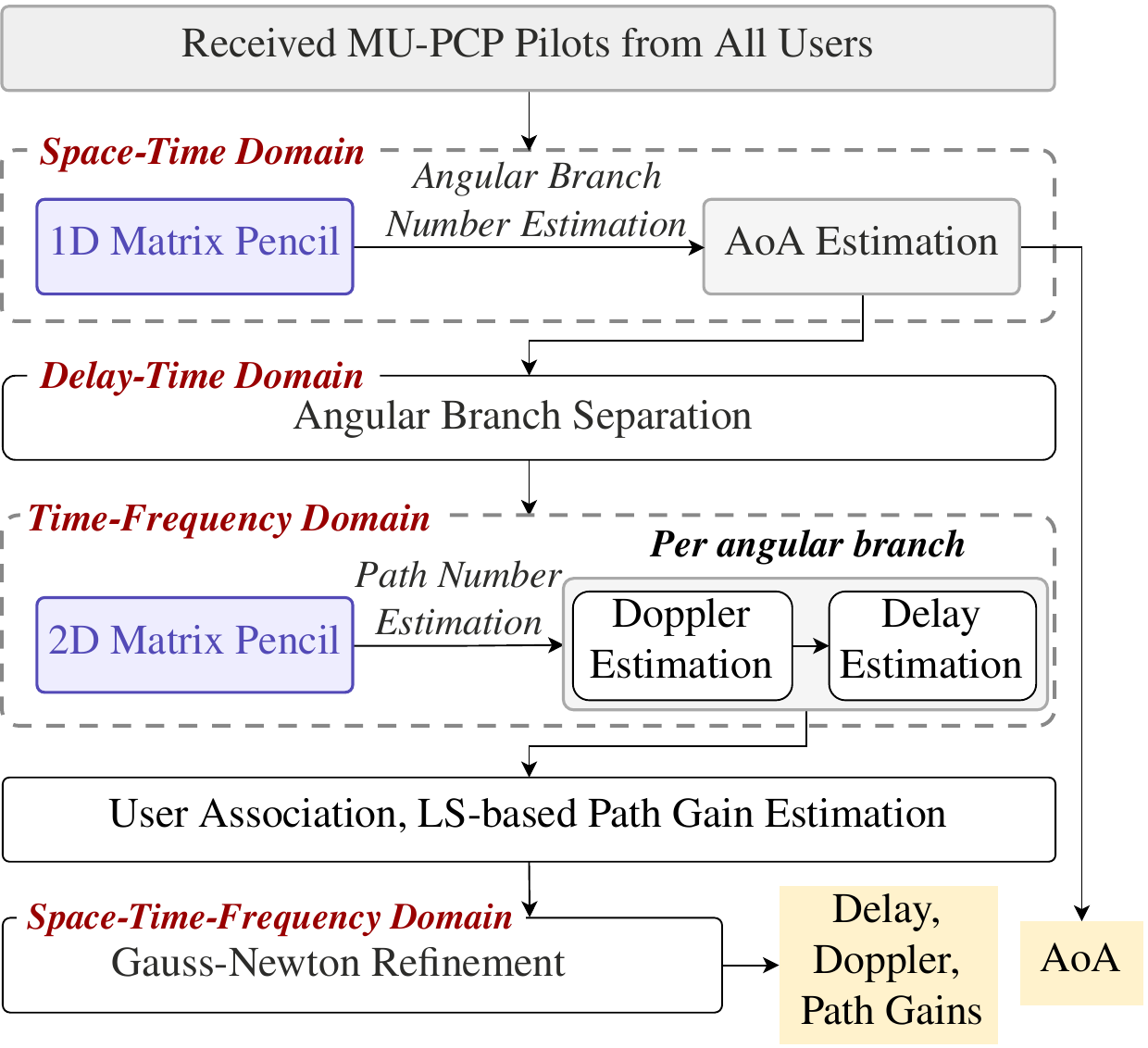}
    \caption{Proposed staged channel parameter estimation framework, illustrated for MU-MP (or MU-W-MUSIC,
with each matrix pencil replaced by polynomial rooting).}
    \label{fig:estimation_structure}
    \vspace{-0.6cm}
\end{figure}

For comparison, we propose MU-W-MUSIC as a generalized version of single-user, single-antenna W-MUSIC~\cite{weighted_music_delay_Doppler_journal} for multiuser MIMO-OTFS using the same signal formulation.
In MU-W-MUSIC, we follow the spatial and temporal processing structure established for MU-MP, as shown in Fig.~\ref{fig:estimation_structure}, but use polynomial rooting for angular and DD parameter estimation.
The DD polynomial coefficients are approximated through spectral sampling for near-grid-independent estimation.
For both methods, we associate the estimated parameters with users according to their Doppler region allocation in MU-PCP.
We then use the associated parameter estimates to obtain the corresponding path gains through least squares (LS).

In our received signal model, we approximate the intra-symbol Doppler phase as constant within each pilot interval.
We apply Gauss-Newton (GN) refinement to account for this approximation and refine the delay, Doppler and path gain estimates.
We then derive the parameter Cramér-Rao lower bounds (CRLBs) to benchmark the estimation accuracy of our proposed technique.
Our numerical analysis show that, after GN refinement, the estimates from both MU-MP and MU-W-MUSIC approach the CRLBs for signal-to-noise ratios (SNRs) above $15$~dB.
Based on our complexity analysis, MU-MP requires an order of magnitude fewer complex multiplications (CMs) than MU-W-MUSIC, at a comparable estimation accuracy, while the latter demonstrates a higher robustness to noise and imperfect power control.
Finally, we examine the performance of both methods with unknown path numbers.
We show that using established methods, e.~g., minimum description length (MDL) \cite{mdl_path_detection}, reliable estimate of the number of paths can be obtained. 
To summarize, the main contributions of this work are as follows.
\begin{itemize}
    \item We establish a multidimensional channel estimation framework for multiuser MIMO-OTFS based on MU-PCP. It exploits the spatial and temporal structure of the received signal formulation to jointly estimate off-grid AoA, delay and Doppler parameters for all users.

    \item Based on this framework, we propose MU-MP, a fully grid-independent, low-complexity technique for staged angular and DD parameter estimation across all users without prior user separation. 

    \item We propose a generalized version of near-grid-independent, single-user and single-antenna W-MUSIC to multiuser MIMO-OTFS as MU-W-MUSIC.

    \item We apply GN refinement to account for intra-symbol Doppler phase variation and derive parameter CRLBs, demonstrating that, after refinement, both methods approach these bounds at moderate-to-high SNRs.

    \item We derive computational complexity expressions for both methods and evaluate their robustness to imperfect power control and unknown angular-branch and path numbers.
\end{itemize}

\vspace{-0.1cm}
\textit{Notation:} Matrices, vectors, scalars and sets use bold uppercase, bold lowercase, normal and calligraphic uppercase letters, respectively.
$|\mathcal A|$ is the cardinality of finite set $\mathcal A$, $|a|$ is the magnitude of $a$ and $[\mathbf A]_{i,j}$ denotes the $(i,j)$-th entry of $\mathbf A$.
$\operatorname{diag}\{\mathbf a\}$ forms a diagonal matrix from $\mathbf a$, and $\operatorname{det}(\mathbf A)$ gives the determinant.
$\operatorname{vec}(\mathbf A)$ stacks the columns of $\mathbf A$ into $\mathbf a$, and $\operatorname{vec}^{-1}_{M\times N}(\mathbf a)$ reshapes $\mathbf a$ into an $M\times N$ matrix using the same ordering.
$(\cdot)^{\rm T}$, $(\cdot)^{\Hermitian}$, $(\cdot)^*$, $(\cdot)^{-1}$ and $(\cdot)^\dagger$ denote transpose, Hermitian transpose, conjugate, inverse and pseudoinverse, respectively.
$\|\cdot\|_2$ and $\|\cdot\|_{\rm F}$ denote Euclidean and Frobenius norms, respectively.
$\otimes$ and $\odot$ denote Kronecker and column-wise Khatri-Rao (KR) products, respectively.
$\Re\{\cdot\}$, $\Im\{\cdot\}$ and $\angle(\cdot)$ give the real, imaginary part and phase angle in radians of a complex number, respectively.
$\mathbf 1_M$ denotes a $M\times1$ all-one vector.
$\mathbf I_L$ and $\mathbf F_M$ denote the $L\times L$ identity matrix and normalized $M$-point DFT matrix, respectively.
$\mathbb E\{\cdot\}$, $\nabla$ and $\delta(\cdot)$ denote expectation, gradient and the Dirac delta function, respectively.
$\lfloor\cdot\rfloor$, $\lceil\cdot\rceil$, $\gcd(a,b)$ and $\langle a\rangle_K$ denote floor, ceiling, greatest common divisor and reduction modulo $K$, respectively.
$\mathcal U[a,b]$ denotes a continuous uniform distribution, while $\mathcal U\{a_1,\ldots,a_K\}$ denotes a discrete uniform distribution over the listed values.

%% file: sections/Multiuser_OTFS_uplink.tex
In this section, we formulate the multiuser MIMO-OTFS uplink with MU-PCP, including the transmit pilot, delay-Doppler-angular channel, and receive signal models. The formulation in this section paves the way towards our proposed multiuser channel estimation in Section~\ref{sec:proposed_mu_estimation}.
\vspace{-0.1cm}
\subsection{OTFS Transmit Signal Model with Embedded Pilot}\label{sec:MU-PCP Pilot Structure and Transmitted Signal}
\vspace{-0.1cm}
We consider a delay-Doppler plane with $M$ delay bins and $N$ Doppler bins shared among $Q$ users. The delay and Doppler resolutions are $\Delta\tau$ and $\Delta \nu$, respectively, where $\Delta\nu=1/(MN\Delta\tau)$, giving 
the total duration and bandwidth of the transmit signals as $T_\mathrm{total}=MN\Delta \tau$ and $B=MN\Delta\nu$, respectively. 
Let $\mathcal{L}_q$ and $\mathcal{D}_q$ denote mutually exclusive sets of DD index tuples assigned to user $q$ for pilot and data transmission, respectively, i.~e., $\mathcal{L}_q\cap\mathcal{D}_{q}=\emptyset$ and $(\mathcal{L}_q\cup\mathcal{D}_{q})\cap(\mathcal{L}_{q'}\cup\mathcal{D}_{q'})=\emptyset,~ \forall q\neq q'$. For a given user $q$, $x_q[l,k]$ denotes the DD domain data symbol at delay bin $l\in\{0,\ldots,M-1\}$ and Doppler bin $k\in\{0,\ldots,N-1\}$
and $x_q[l,k]=0$ for $(l,k)\notin\mathcal{L}_q\cup\mathcal{D}_q$.

Following the Zak transform-based OTFS formulation in \cite{zak_otfs} and \cite{weighted_music_delay_Doppler_journal}, the transmit signal of user $q$, before cyclic prefix (CP) addition at the beginning of each OTFS frame, is
\begin{equation}
    s_q(t) = \frac{1}{\sqrt{N}}\!\sum_{l=0}^{M-1}\!\sum_{k = 0}^{N-1} \! x_q[l,k]\!\!\sum_{n= 0}^{N-1} g(t-\!l\Delta\tau\!-nT)e^{j\frac{2 \pi kn}{N}},    \label{eq:user_transmit_overall_signal}
\end{equation}
where $n=0,\ldots,N-1$ is the Zak-transform period index with $T=M\Delta\tau$ being its period, and $g(t)=({1}/{\sqrt{\Delta\tau}})\sinc(t/\Delta\tau)$ is a unit-energy sinc Nyquist pulse.

\begin{figure}[t]
    \centering
    \vspace{-0.2cm}
    \includegraphics[width=0.9\linewidth]{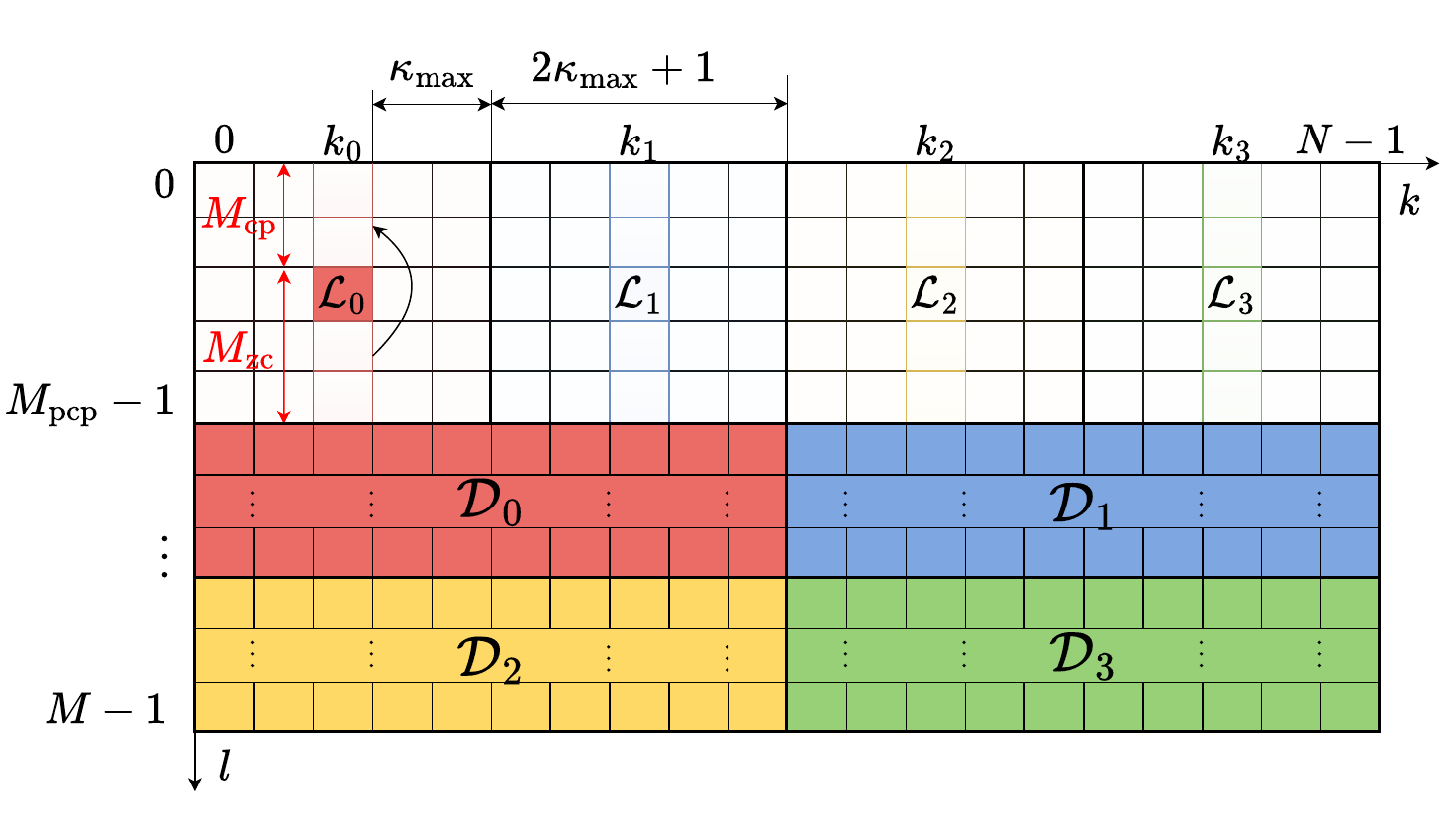}
    \vspace{-0.2cm}
    \caption{The MU-PCP Structure.}
    \label{fig:pilot_figure}
    \vspace{-0.4cm}
\end{figure}

For channel parameter estimation, we adopt the embedded pilot, MU-PCP, which was introduced for synchronization and channel estimation in \cite{mu_pcp}. In MU-PCP, a common pilot region is reserved along the delay dimension for all the users, within which their pilots are multiplexed along the Doppler dimension.
To keep received pilots at the base station separated and ensure resolvable Doppler shifts, $2\kappa_{\max}$ zero guard Doppler bins are inserted between adjacent users' pilots, see Fig.~\ref{fig:pilot_figure}, where $\kappa_{\max}=\lceil\nu_{\max}/\Delta\nu\rceil$ is the normalized Doppler spread of the channel. 
Hence, $Q \le \left\lfloor {N}/{(2\kappa_{\max}+1)} \right\rfloor$ users can be supported \cite{mu_pcp}.

We employ the same Zadoff-Chu (ZC) sequence $x_{\rm zc}[l]=e^{-j\pi u l(l+1)/M_{\rm zc}}$ for all users with $l=0,\ldots,M_{\rm zc}-1$ where $M_{\rm zc}$ is an odd number, the root index $u$ is relatively prime with respect to $M_{\rm zc}$, i.~e., $\gcd(u,M_{\rm zc})=1$.
The last $M_{\rm cp}$ samples of $x_{\rm zc}[l]$ are copied to the beginning as a CP, resulting in a total pilot length of $M_{\rm pcp}=M_{\rm cp}+M_{\rm zc}<M$.
For a maximum delay $\tau_{\max}$ across all users, normalized as $\ell_{\max}=\lceil\tau_{\max}/\Delta\tau\rceil$, the CP length is chosen as $\ell_{\max}\leq M_{\rm cp}\leq M_{\rm zc}$. 
The pilot for user $q$ is then placed in the delay bins $l=0,\ldots,M_{\rm pcp}-1$ and the Doppler bin $k_q=\lfloor \frac{N}{2Q}\rfloor+q\lfloor \frac{N}{Q}\rfloor$ as
\begin{equation}
x_q[l,k_q] \!=\!
\begin{cases}
x_{\rm zc}[l+M_{\rm zc}-M_{\rm cp}], \!\!\!& 0 \!\le l \le \!M_{\rm cp}-1, \\
x_{\rm zc}[l-M_{\rm cp}], & M_{\rm cp}\! \le l \!\le\! M_{\rm pcp}\!-\!1.
\end{cases}
\label{eq:pcp_structure}
\end{equation}

In this paper, we absorb the interference from data on pilot due to the fractional delay shifts of the channel into noise and focus only on pilot transmission in the following formulation. Thus, the transmit pilot signal for user \(q\) is 
\begin{align}   
    \widetilde{s}_q(t) \!=\! \frac{1}{\sqrt{N}} \!\! \!\sum_{l=0}^{M_{\rm pcp}-1}\sum_{n = 0}^{N-1}\!  x_q[l,k_q]g(t-\!l\Delta\tau\!-nT)e^{j\frac{2 \pi k_qn}{N}}.
    \label{eq:transmitted_pilot_time}
\end{align}
The continuous-time pilot signal $\widetilde{s}_q(t)$ is then transmitted from the $N_{\rm t}$ antennas of user $q$ using a predetermined beamforming vector $\mathbf{w}_q=[w_{q,0},\ldots,w_{q,N_{\rm t}-1}]^{\rm T}$ with $\|\mathbf{w}_q\|_2 = 1$, yielding
the continuous-time spatial transmit signal
$\overline{\mathbf s}_q(t)=\widetilde{s}_q(t)\mathbf{w}_q=[\overline{s}_{q,0}(t),\ldots,\overline{s}_{q,N_{\rm t}-1}(t)]^{\rm T}$.

\vspace{-0.2cm}
\subsection{Delay-Doppler-angular Channel Model}\label{sec:delay_doppler_angular_channel_model}
The delay-Doppler-angular (DDA) domain channel impulse response for user $q$ with $P_q$ propagation paths is \cite{sayeed2004fundamental}
\begin{equation}
h_q(\tau, \nu, \phi,\varphi)\!=\!\!\!\sum_{i \in \mathcal{P}_q} \!\! \widetilde h_{i,q} \delta(\tau-\tau_{i,q}) \delta(\nu-\nu_{i,q})\delta(\phi-\phi_{i,q})\delta(\varphi-\varphi_{i,q}), \notag
\label{eq:multipathchannel_dirac}
\end{equation}
where $\widetilde h_{i,q}$, $\tau_{i,q}$, $\nu_{i,q}$, $\phi_{i,q}$ and $\varphi_{i,q}$ denote the path gain, delay, Doppler shift, angle of arrival (AoA) and angle of departure (AoD) for path $i$ of user $q$, respectively.
For each user $q\in\{0,\ldots,Q-1\}$, we define $\mathcal P_q=\{0,1,\ldots,P_q-1\}$ as the path-index set.

In an uplink MIMO channel with $N_{\rm t}$ transmit antennas and $N_{\rm r}$ receive antennas, the corresponding delay-Doppler-space (DDS) domain channel response is represented as
\begin{align}
{\mathbf{H}}^{\mathrm{DDS}}_{q}(\tau,\nu)
&=
\iint h_q(\tau,\nu,\phi,\varphi)
\mathbf a_\mathrm{r}(\phi)
\mathbf{a}_\mathrm{t}^\Hermitian(\varphi)
\mathrm{d}\varphi \mathrm{d}\phi
\notag \\
&=
\sum_{i \in \mathcal{P}_q}
\widetilde h_{i,q}
\mathbf{a}_\mathrm{r}(\phi_{i,q})
\mathbf a_\mathrm{t}^\Hermitian(\varphi_{i,q})
\delta(\tau\!-\!\tau_{i,q})
\delta(\nu\!-\!\nu_{i,q}), \notag
\end{align}
where $\mathbf{a}_\mathrm{t}(\varphi) \in \mathbb{C}^{N_\mathrm{t} \times 1}$ and $\mathbf{a}_\mathrm{r}(\phi) \in \mathbb{C}^{N_\mathrm{r} \times 1}$ are transmit and receive steering vectors, respectively, with $\phi_{i,q}, \varphi_{i,q} \in (-\frac{\pi}{2},\frac{\pi}{2}]$.  
For uniform linear arrays (ULAs) with antenna spacing $d = \lambda/2$, they are defined as
\begin{align} 
\mathbf a_{\rm t}(\varphi)
&
\triangleq
\frac{1}{\sqrt{N_{\rm t}}}\left[
1, e^{-j \frac{2 \pi d\sin \varphi}{\lambda}} , \cdots , e^{-j \frac{2 \pi d\sin \varphi(N_\mathrm{t}-1)}{\lambda}}
\right]^{\rm{T}},
\label{eq:spatial_steering_vector_tx}\\
\mathbf a_{\rm r}(\phi)
&
\triangleq
\frac{1}{\sqrt{N_{\rm r}}}\left[
1, e^{-j \frac{2 \pi d \sin \phi}{\lambda} } , \cdots , e^{-j \frac{2 \pi d\sin \phi(N_\mathrm{r}-1)}{\lambda}}
\right]^{\rm{T}}.\label{eq:spatial_steering_vector_rx}
\end{align}
After sampling at the Nyquist rate with $T_{\rm s}=\Delta\tau$, the normalized delay and Doppler shifts are $\ell_{i,q}={\tau_{i,q}}/{\Delta \tau}$ and $\kappa_{i,q}={\nu_{i,q}}/{\Delta \nu}$, respectively, with $\ell_{i,q} \in [0,\ell_{\max}]$ and $\kappa_{i,q}\in[-\kappa_{\max},\kappa_{\max}]$.
It is worth highlighting that we consider delays $\ell_{i,q}$ and Doppler shifts $\kappa_{i,q}$ with both integer and fractional parts.

\vspace{-0.2cm}

\subsection{Receive Signal Model}\label{sec:Received Signal Model}
After the pilot signal $\overline{\mathbf s}_q(t)$ for a given user $q$ propagates through the channel, it can be expressed as
\begin{align}
\overline{\mathbf r}_q(t)
&= 
\iint {\mathbf{H}}^{\mathrm{DDS}}_{q}(\tau,\nu)\overline{\mathbf s}_q(t-\tau)e^{j2\pi\nu t} \mathrm{d}\tau\mathrm{d}\nu \notag
\\
&=
\sum_{i \in \mathcal{P}_q}
h_{i,q}
\mathbf a_{\rm r}(\phi_{i,q})
\widetilde{s}_q(t-\tau_{i,q})
e^{j2\pi\nu_{i,q} t},
\label{eq:rx_continuous_time_per_user}
\end{align}
where $h_{i,q}=\widetilde h_{i,q}\mathbf a_{\rm t}^{\rm H}(\varphi_{i,q})\mathbf{w}_q$ is the effective gain for path $i$ of user $q$ which incorporates the AoD response and transmit beamforming. Each path $i\in\mathcal P_q$ is associated with the DDA tuple $\!(\ell_{i,q},\kappa_{i,q},\!\phi_{i,q})\!$ and their corresponding effective path gain $h_{i,q}$. 
We regard paths $i\in\mathcal{P}_q$ and $j\in\mathcal{P}_{q'}$, associated with users
$q,q'\in\{0,\ldots,Q-1\}$, respectively, as distinct if their DDA tuples differ in at least one component.

Sampling the signal in \eqref{eq:rx_continuous_time_per_user} at the time instants $l\Delta\tau$, and using \eqref{eq:transmitted_pilot_time}, we obtain the discrete-time spatial signal
$\overline{\mathbf r}_q[l]=[\overline r_{q,0}[l],\ldots,\overline r_{q,N_{\rm r}-1}[l]]^{\rm T}$, for $l=0,\ldots,MN-1$, as
\begin{align}
\overline{\mathbf r}_q[l]
&=
\frac{1}{\sqrt{N}}\sum_{i \in \mathcal{P}_q}
\sum_{n=0}^{N-1}
h_{i,q}
\mathbf a_{\rm r}(\phi_{i,q})\sum_{l'=0}^{M_{\rm pcp}-1}
x_q[l',k_q]
\notag\\
&\times
g\!\left((l-l'-nM-\ell_{i,q})\Delta\tau\right)
e^{j\frac{2\pi k_q n}{N}}
e^{j\frac{2\pi\kappa_{i,q}l}{MN}}.
\label{eq:MIMO_received_signal_fractional}
\end{align}
By stacking the spatial signal samples $\overline{\mathbf r}_q[l]$ at the time instants $l$, the space-time signal vector for user $q$ at the BS is represented as $\mathbf{r}_q=[\overline{\mathbf r}_q^{\rm T}[0],\ldots,\overline{\mathbf r}_q^{\rm T}[MN-1]]^{\rm T}\in\mathbb C^{MNN_{\rm r}\times1}$. 

Next, we express $\mathbf{r}_q$ using delay and Doppler shift matrices, laying the basis for subsequent derivations in the following sections. To this end, let us consider $\widetilde{s}_q(t)$ in \eqref{eq:transmitted_pilot_time} at the integer sampling instants $l\Delta\tau$ for $l = 0, \ldots, MN-1$, as
\begin{equation}
\widetilde{s}_q[l]
=
\frac{1}{\sqrt{N\Delta \tau}}
\sum_{n=0}^{N-1}
\sum_{l'=0}^{M_{\rm pcp}-1}
x_q[l',k_q]
\delta[l-l'-nM]
e^{j\frac{2\pi k_q n}{N}},
\label{eq:sampled_transmit_pilot_signal}
\end{equation}
where $g((l-l'-nM)\Delta\tau)=({1}/{\sqrt{\Delta\tau}})\delta[l-l'-nM]$ since $g(t)$ is a Nyquist pulse.
The sampled temporal vector is then formed as
$\widetilde{\mathbf s}_q=[\widetilde{s}_q[0],\ldots,\widetilde{s}_q[MN-1]]^{\rm T}$.
Assuming a $\sinc$ pulse-shaping filter, the delay shift $\ell_{i,q}$ with integer and fractional parts is realized by multiplying $\widetilde{\mathbf s}_q$ with the shift matrix
\begin{equation}
\boldsymbol{\Pi}^{\ell_{i,q}}
=
\mathbf{I}_N \otimes
\left(
\mathbf{F}_M^\Hermitian
{\mathbf{B}}^{\ell_{i,q}}
\mathbf{F}_M
\right),
\label{eq:equivalent_isi_free_delay}
\end{equation}
where $\mathbf{F}_{M}$ is the $M$-point normalized DFT matrix and
$\mathbf{B}^{\ell_{i,q}}=\operatorname{diag}\{\mathbf{b}_M(\ell_{i,q})\}$ is the frequency domain phase shift matrix with the delay steering vector
\begin{align}
\mathbf{b}_M(\ell_{i,q})\!
\triangleq\!
\left[
1, e^{-j \frac{2 \pi}{M} \ell_{i,q}} ,\!\cdots\! , e^{-j \frac{2 \pi (M-1)}{M} \ell_{i,q}}
\right]^{\rm{T}}\!\!\!,
\label{eq:delay_steering_vec_M}
\end{align}

The Doppler shift is then realized by the matrix
\begin{equation}
\boldsymbol{\Delta}^{\kappa_{i,q}}=\operatorname{diag}\left\{\mathbf{v}_N(\kappa_{i,q}) \otimes \mathbf{v}_M(\kappa_{i,q})\right\},
\label{eq:doppler_steering_vec}
\end{equation}
where
\vspace{-0.1cm}
\begin{align}
\mathbf{v}_N(\kappa_{i,q}) &\triangleq\left[1, e^{j \frac{2 \pi}{N} \! \kappa_{i,q}} ,\cdots , e^{j \frac{2 \pi (N-1)}{N} \kappa_{i,q}}\right]^{\rm{T}},
\label{eq:doppler_steering_vec_N}\\
\mathbf{v}_M(\kappa_{i,q}) &\triangleq\left[
1, e^{j \frac{2 \pi}{MN} \kappa_{i,q}} , \cdots , e^{j \frac{2\pi\!(M-1)}{MN} \!\kappa_{i,q}}
\right]^{\rm{T}} \!\!
\label{eq:doppler_steering_vec_M}
\end{align}
are the slow-time and fast-time Doppler steering vectors, respectively \cite{isachenk}.

Within the $n$-th Zak-transform period, the sample index in \eqref{eq:MIMO_received_signal_fractional} can be written as $l=nM+m'$ with $m'=0,\ldots,M-1$. Since we focus on pilot transmission and $M_{\rm pcp}$ is relatively small compared with $M$, the Doppler shift term can be approximated as
$e^{j{2\pi\kappa_{i,q}l}/{MN}}
=
e^{j{2\pi\kappa_{i,q}n}/{N}}
e^{j{2\pi\kappa_{i,q}m'}/{MN}}
\approx
e^{j{2\pi\kappa_{i,q}n}/{N}}$
\cite{weighted_music_delay_Doppler_journal,bempilot}.
Hence, the Doppler shift matrix can be approximated as
\begin{equation}
\boldsymbol{\Delta}^{\kappa_{i,q}}\approx\widetilde{\boldsymbol{\Delta}}^{\kappa_{i,q}} =\operatorname{diag}\left\{\mathbf{v}_N(\kappa_{i,q}) \otimes \mathbf{1}_M\right\}.
    \label{eq:equivalent_ici_free_Doppler}
\end{equation}
Here, $\widetilde{\boldsymbol{\Delta}}^{\kappa_{i,q}}$ denotes the approximate Doppler modulation matrix obtained by neglecting the intra-symbol Doppler phase variation.  

Using the delay and Doppler shift matrices, the receive signal vector from user $q$ is expressed as $\mathbf{r}_q=\sum_{i \in \mathcal{P}_q}
\!h_{i,q}\!
\left[
\left(
\boldsymbol{\Pi}^{\ell_{i,q}}
\widetilde{\boldsymbol{\Delta}}^{\kappa_{i,q}}
\right)
\widetilde{\mathbf s}_q
\right]
\otimes
\mathbf a_{\rm r}(\phi_{i,q})$
and thus, the received signal from all users at the BS, $\mathbf{r}=\sum_{q=0}^{Q-1}\mathbf{r}_q$, is given by%
\begin{align}
\mathbf{r}
&=
\sum_{q=0}^{Q-1}
\sum_{i \in \mathcal{P}_q}
h_{i,q}
\left(
\boldsymbol\Pi^{\ell_{i,q}}
\widetilde{\boldsymbol\Delta}^{\kappa_{i,q}}
\widetilde{\mathbf s}_q\right)
\otimes
\mathbf a_{\rm r}(\phi_{i,q})
+
\boldsymbol{\eta},
\label{eq:MIMO_rx_vector_approx}
\end{align}
where $\boldsymbol\eta = \boldsymbol\eta_{\rm n} + \boldsymbol\eta_{\rm d}$, $\boldsymbol\eta_{\rm n}\sim\mathcal{CN}(\mathbf{0},\sigma^2\mathbf I_{MNN_{\rm r}})$ denotes the additive white Gaussian noise (AWGN) with variance $\sigma^2$ and $\boldsymbol\eta_{\rm d}$ represents interference from data on pilot.

From the receive signal in \eqref{eq:MIMO_rx_vector_approx}, we aim to estimate the delay \(\ell_{i,q}\), physical Doppler \(\kappa_{i,q}\), AoA \(\phi_{i,q}\) and effective path gain \(h_{i,q}\) of every propagation path. Motivated by the separable AoA and DD factors of the Kronecker product, we propose a multistage framework in Section~\ref{sec:proposed_mu_estimation}. We first estimate the AoAs to separate the paths into angular branches, each comprising the paths from all users that share the same AoA,  and then we exploit the MU-PCP structure to jointly estimate the DD parameters of all users within each branch without prior user separation filtering.

\vspace{-0.5cm}

%% file: sections/proposed_channel_parameter_estimation.tex
Based on the received signal model in \eqref{eq:MIMO_rx_vector_approx}, we propose a fully grid-independent multiuser matrix pencil technique to jointly estimate the channel parameters of all users.
We first form a spatial matrix pencil to estimate the AoAs and use these estimates to separate the receive signal into angular branches.
Within each branch, we arrange the receive signal in block-Hankel form to construct a Doppler matrix pencil.
We estimate the Doppler shifts from this pencil, then project the branch signal onto the estimated Doppler subspace to recover the paired delays. The path gains are subsequently estimated via LS, and the parameters are then associated with their users.

\vspace{-0.2cm}

\subsection{AoA Estimation and Angular-Branch Separation}
\label{sec:stage_angular_branch_separation}

In \eqref{eq:MIMO_rx_vector_approx}, the receive steering vector $\mathbf a_{\rm r}(\phi_{i,q})$ represents the angular response of path $i$ of user $q$ separately from its DD response. Therefore, we first construct a spatial matrix pencil from  snapshots of receive pilot at the receive antennas to estimate the distinct AoAs and separate the receive signal into angular branches.

Let $\{\phi_a\}_{a=0}^{P_{\rm A}-1}$ represent the $P_{\rm A}$ distinct AoAs among all users' paths.
The spatial snapshot $\overline{\mathbf r}[l]=[\overline r_0[l],\ldots,\overline r_{N_{\rm r}-1}[l]]^{\rm T}$ contains the receive samples across the antenna array at time index $l$.
We select the $NM_{\rm pcp}$ snapshots corresponding to the pilot region,
and construct the Hankel matrix for each selected snapshot $l= 0, \ldots, NM_{\rm pcp}-1$ as
\begin{equation}
\overline{\mathbf R}[{l}]
=
\begin{bmatrix}
\overline r_0[l] & \overline r_1[l] & \cdots & \overline r_{N_{\rm s,c}-1}[l]\\
\overline r_1[l] & \overline r_2[l] & \cdots & \overline r_{N_{\rm s,c}}[l]\\
\vdots & \vdots & \ddots & \vdots\\
\overline r_{N_{\rm s,p}-1}[l]&
\overline r_{N_{\rm s,p}}[l]&
\cdots &
\overline r_{N_{\rm r}-1}[l]
\end{bmatrix},\notag
\label{eq:AoA_Hankel} 
\end{equation}
where $N_{{\rm s},{\rm p}} < N_{\rm r}$ is the spatial pencil parameter that specifies the number of rows and $N_{{\rm s},{\rm c}}=N_{\rm r}-N_{{\rm s},{\rm p}}+1$ represents number of columns, respectively. For AoA recovery, the Hankel matrix dimensions need to satisfy $P_{\rm A}\le\min\{NM_{\rm pcp} N_{\rm s,p},N_{\rm s,c}-1\}$. Vertically stacking the Hankel matrices $\overline{\mathbf R}[{l}]$ for $l = 0, \ldots, NM_{\rm pcp}-1$, we obtain $\overline{\mathbf R}_{\rm S}
 =[\overline{\mathbf R}^{\rm T}[0],\cdots,\overline{\mathbf R}^{\rm T}[NM_{\rm pcp}-1]]^{\rm T}\in \mathbb{C}^{NM_{\rm pcp}N_{\rm s,p} \times N_{\rm s,c}}$ that is used for joint AoA estimation.

Next, we construct two sub-matrices $\overline{\mathbf R}_{{\rm S},{\rm r}}$ and $\overline{\mathbf R}_{{\rm S},{\rm l}}$, by removing the first and last columns of $\overline{\mathbf R}_{\rm S}$
, respectively. Consequently, the spatial matrix pencil (MP) and the generalized eigenvalue problem (GEP) are formed as 
\begin{equation}
\left(
\overline{\mathbf R}_{{\rm S},{\rm r}}
-
\overline{\lambda}_a
\overline{\mathbf R}_{{\rm S},{\rm l}}
\right)
\overline{\mathbf u}_a
=
\mathbf 0,
\label{eq:AoA_GEP}
\end{equation}
with its generalized eigenvalues and eigenvectors being $\overline{\lambda}_a$ and $\overline{\mathbf u}_a$, for $a=0,\ldots,P_{\rm A}-1$, respectively. 
For the ULA, these generalized eigenvalues satisfy $\overline{\lambda}_a=z_{\phi_a}=e^{-j\pi\sin\phi_a}$ \cite{mp1995og,mp_doa}.
We solve the GEP using the
rank-$P_{\rm A}$ signal subspace obtained from
$\overline{\mathbf R}_{{\rm S},{\rm l}}
=
\overline{\mathbf U}_{\rm s}\overline{\boldsymbol\Sigma}_{\rm s}
\overline{\mathbf Q}_{\rm s}^{\rm H}
+
\overline{\mathbf U}_{\rm n}\overline{\boldsymbol\Sigma}_{\rm n}
\overline{\mathbf Q}_{\rm n}^{\rm H}$. At this stage, $P_{\rm A}$ is estimated as the number of dominant
singular values above the noise floor \cite{mp_svd}.
The matrix
$\overline{\boldsymbol\Sigma}_{\rm s}\in
\mathbb C^{P_{\rm A}\times P_{\rm A}}$
contains the $P_{\rm A}$ dominant singular values, with the corresponding left and right singular vectors in
$\overline{\mathbf U}_{\rm s}\in
\mathbb C^{NM_{\rm pcp} N_{\rm s,p}\times P_{\rm A}}$
and
$\overline{\mathbf Q}_{\rm s}\in
\mathbb C^{(N_{\rm s,c}-1)\times P_{\rm A}}$,
respectively. Projecting the MP, $(
\overline{\mathbf R}_{{\rm S},{\rm r}}
-
\overline{\lambda}_a
\overline{\mathbf R}_{{\rm S},{\rm l}})$, from \eqref{eq:AoA_GEP} onto the signal subspaces yields
\begin{equation}
\overline{\mathbf U}_{\rm s}^{\rm H}
\left(
\overline{\mathbf R}_{{\rm S},{\rm r}}
-\overline{\lambda}_a\overline{\mathbf R}_{{\rm S},{\rm l}}
\right)
\overline{\mathbf Q}_{\rm s}
=
\overline{\mathbf U}_{\rm s}^{\rm H}
\overline{\mathbf R}_{{\rm S},{\rm r}}
\overline{\mathbf Q}_{\rm s}
-\overline{\lambda}_a\overline{\boldsymbol\Sigma}_{\rm s}.
\label{eq:AoA_MP_reduced_pencil}
\end{equation}
Its right-hand side forms a reduced $P_{\rm A}\times P_{\rm A}$ pencil, whereas the original spatial pencil has dimension $NM_{\rm pcp}N_{\rm s,p}\times(N_{\rm s,c}-1)$.
The solutions of \eqref{eq:AoA_GEP} are therefore given by the eigenvalues of $\overline{\boldsymbol\Sigma}_{\rm s}^{-1}\overline{\mathbf U}_{\rm s}^{\rm H}\overline{\mathbf R}_{{\rm S},{\rm r}}\overline{\mathbf Q}_{\rm s}$ according to \eqref{eq:AoA_MP_reduced_pencil}. For the spatial-pole estimates $\widehat{z}_{\phi_a}=\overline{\lambda}_a=e^{-j\pi\sin\phi_a}$, $a=0,\ldots,P_{\rm A}-1$, the AoAs are then estimated as
\begin{equation}
\widehat\phi_{a}
=
\arcsin\!\left(
-{\angle \widehat z_{\phi_{a}}}/{\pi}
\right).
\label{eq:AoA_MP}
\end{equation}

We next use the estimated AoAs to separate the receive signal into angular branches. 
Distinct paths, as defined in Section \ref{sec:Received Signal Model}, with different delay or Doppler shift may share the same AoA, i.e., $\phi_{i,q}=\phi_{j,q'}=\phi_a$ with $i\in\mathcal P_q$ and $j\in\mathcal P_{q'}$, of user $q, q'\in\{0,\ldots,Q-1\}$. 
The path set of user $q$ is therefore partitioned as
\begin{equation}
\mathcal P_q
=
\bigcup_{a=0}^{P_{\rm A}-1}\mathcal P_{q,a},\ \
\mathcal P_{q,a}
=
\left\{i
\;\middle|\;
i\in\mathcal P_q,\   \phi_{i,q}=\phi_a
\right\},
\label{eq:AoA_partition}
\end{equation}
where the subset $\mathcal P_{q,a}$ contains the indices of user $q$'s paths in angular branch $a$. 
When two AoA values are close and satisfying $\pi(N_{\rm r}-1)|\sin\phi_a-\sin\phi_{a'}|\ll1$, we group them into the same angular branch and represent both by $\phi_a$.
The number of paths from all users in branch $a$ is $P_a=\sum_{q=0}^{Q-1}P_{q,a}$, with $P_{q,a}=|\mathcal P_{q,a}|$. The total number of propagation paths is $P_{\rm tot}=\sum_{q=0}^{Q-1}P_q=\sum_{a=0}^{P_{\rm A}-1}P_a$, where $P_{\rm A}\leq P_{\rm tot}$ and $P_{\rm A}\leq N_{\rm r}$. 
Using this angular partition, we express the receive signal model in \eqref{eq:MIMO_rx_vector_approx} in the space-time (ST) matrix as
\begin{align}
\mathbf R_{\rm ST}
&=
\operatorname{vec}^{-1}_{N_{\rm r}\times MN}(\mathbf r)
=\mathbf A_{\rm r}\mathbf R_{\rm AT}
+\mathbf W,
\label{eq:AoA_observation_model}
\end{align}
where $\mathbf R_{\mathrm{ST}}=
\left[
\overline{\mathbf r}[0],
\overline{\mathbf r}[1],
\cdots,
\overline{\mathbf r}[MN-1]
\right]$, 
$\mathbf A_{\rm r}=[\mathbf a_{\rm r}(\phi_0),\ldots,\mathbf a_{\rm r}(\phi_{P_{\rm A}-1})]$ is the receive steering matrix and $\mathbf W$ denotes the effective interference matrix comprising AWGN and data interference. 
The angular-time (AT) signal matrix $\mathbf{R}_{\rm AT}=[\mathbf{r}_{{\rm DT},0},\ldots,\mathbf{r}_{{\rm DT},P_{\rm A}-1}]^{\rm T}\in\mathbb C^{P_{\rm A}\times MN}$ has $\mathbf r_{{\rm DT},a}^{\rm T}$ as its $a$-th row, where 
\begin{equation}
  \mathbf r_{{\rm DT},a} =  \sum_{q=0}^{Q-1}\sum_{i\in\mathcal P_{q,a}}
h_{i,q}
(\boldsymbol\Pi^{\ell_{i,q}}
\widetilde{\boldsymbol\Delta}^{\kappa_{i,q}})\widetilde{\mathbf s}_q  =\sum_{q=0}^{Q-1} \widetilde{\mathbf H}_{q,a}^{\rm DT}\widetilde{\mathbf s}_q 
  \label{eq:delay_time_receive_signal}
\end{equation}
is the aggregate delay-time (DT) domain signal from all paths in angular branch $a$ across all users. We define
\begin{equation}
\widetilde{\mathbf H}_{q,a}^{\rm DT}
=\sum_{i\in\mathcal P_{q,a}}
h_{i,q}
\boldsymbol\Pi^{\ell_{i,q}}
\widetilde{\boldsymbol\Delta}^{\kappa_{i,q}}
\in\mathbb C^{MN\times MN}
\label{eq:effective_user_dt_channel}
\end{equation}
is the effective channel matrix of user $q$ in angular branch $a$ in the DT domain.

Using the estimated AoAs, we reconstruct the steering matrix in \eqref{eq:AoA_observation_model} as $\widehat{\mathbf A}_{\rm r}
=
[
\mathbf a_{\rm r}(\widehat\phi_0),
\mathbf a_{\rm r}(\widehat\phi_1),
\ldots,
\mathbf a_{\rm r}(\widehat\phi_{P_{\rm A}-1})
]$.
Subsequently, we estimate the signal matrix ${\mathbf R}_{\rm AT}$ through the zero-forcing (ZF) projection as
\begin{equation}
\widehat{\mathbf R}_{\rm AT}
\!=\!
\left(
\widehat{\mathbf A}_{\rm r}^{\rm H}
\widehat{\mathbf A}_{\rm r}
\right)^{-1}\!\!
\widehat{\mathbf A}_{\rm r}^{\rm H}
\mathbf R_{\rm ST}
\!=\![\widehat{\mathbf r}_{{\rm DT},0},\ldots,\widehat{\mathbf r}_{{\rm DT},P_{\rm A}-1}]^{\rm T}.
\label{eq:ZF_projection}
\end{equation}
The rows of $\widehat{\mathbf R}_{\rm AT}$, i.~e., $\widehat{\mathbf r}_{{\rm DT},a}^{\rm T}$ represent the DT domain sample estimates at the angles $\phi_a$ which can be rearranged in matrix form as $\widehat{\mathbf R}_{{\rm DT},a}
=
\operatorname{vec}^{-1}_{M\times N}
(\widehat{\mathbf r}_{{\rm DT},a})
\in\mathbb C^{M\times N}$.
Applying $M$-point DFT to columns of matrices $\widehat{\mathbf R}_{{\rm DT},a}$, we obtain the received signals in time-frequency (TF) domain as
\begin{align}
\widehat{\mathbf R}_{{\rm TF},a}
&=
\sum_{q=0}^{Q-1}
\sum_{i\in\mathcal P_{q,a}}
h_{i,q}
\mathbf B^{\ell_{i,q}}
\mathbf X_{{\rm f},q}
\operatorname{diag}\{\mathbf v_N(\kappa_{i,q})\}
+
\widetilde{\mathbf W}
\notag\\
&=
\widetilde{\mathbf X}_{\rm f}
\sum_{q=0}^{Q-1}
\sum_{i\in\mathcal P_{q,a}}
h_{i,q}
\mathbf b_M(\ell_{i,q})
\mathbf v_N^{\rm T}(\kappa_{i,q}^{\mathrm{obs}})
+
\widetilde{\mathbf W},
\label{eq:effective_RTF_model}
\end{align}
where
$\mathbf X_{{\rm f},q}
=\mathbf F_M\operatorname{vec}^{-1}_{M\times N}
(\widetilde{\mathbf s}_q)
\in\mathbb C^{M\times N}$
is the TF pilot matrix of user $q$, obtained from the sampled pilot
signal in \eqref{eq:sampled_transmit_pilot_signal}.
Since all users employ the same pilot sequence in
\eqref{eq:pcp_structure}, its $n$-th column is
$(1/\sqrt{N\Delta\tau})\mathbf x_{\rm f}e^{j2\pi k_qn/N}$,
where $\mathbf x_{\rm f}\in\mathbb C^{M\times1}$ is the
$M$-point DFT of the zero-padded pilot sequence.
We separate this common frequency-domain vector from the user-specific
pilot phase and define
$\widetilde{\mathbf X}_{\rm f}
=(1/\sqrt{N\Delta\tau})\operatorname{diag}\{\mathbf x_{\rm f}\}$.
The pilot phase $e^{j2\pi k_qn/N}$ combines with the physical Doppler
phase $e^{j2\pi\kappa_{i,q}n/N}$ to give
$e^{j2\pi(\kappa_{i,q}+k_q)n/N}$.
Accordingly, we define
$\kappa_{i,q}^{\mathrm{obs}}=\kappa_{i,q}+k_q$
as the observed Doppler shift of path $i$ from user $q$ at the BS,
which gives the second equality in \eqref{eq:effective_RTF_model}.
The observed Doppler lies in the vicinity of the known pilot Doppler
index $k_q$, while $\kappa_{i,q}$ is the unknown physical Doppler shift.
The matrix $\widetilde{\mathbf W}\in\mathbb C^{M\times N}$
denotes the effective interference after ZF projection and the DFT
along the delay axis, comprising transformed noise and data
interference, with its angular-branch index omitted for notational
simplicity.

Equation \eqref{eq:effective_RTF_model} shows that, under MU-PCP, the TF-domain receive signal in each angular branch exhibits a 2D exponential structure. In the following, we develop a matrix pencil-based grid-independent method for Doppler shift and delay estimation thanks to this structure.

\vspace{-0.5cm}

\subsection{Doppler Estimation}
\label{sec:mp_doppler_estimation}

MU-PCP embeds the user-specific offsets into the Doppler phase progression. Therefore, we first apply the matrix pencil to jointly estimate the observed-Doppler poles of all paths and then use these estimates to recover their corresponding delays.

We first eliminate the pilot from \eqref{eq:effective_RTF_model} to obtain $\widetilde{\mathbf R}_{{\rm TF},a}=\widetilde{\mathbf X}_{\rm f}^{\dagger}\widehat{\mathbf R}_{{\rm TF},a}$.
To exploit the Doppler and delay phase progressions along the time and frequency dimensions, respectively, we use $\widetilde{\mathbf R}_{{\rm TF},a}$ to build a block-Hankel matrix. 
For each slow-time index $n=0, \ldots, N-1$, we first construct a inner Hankel matrix $\widetilde{\mathbf{R}}_{a}[n]$ by arranging the frequency domain samples in the $n$-th column of $\widetilde{\mathbf R}_{{\rm TF}}$ as
\begin{equation}
\widetilde{\mathbf{R}}_{a}[n]\! = \!\!
\begin{bmatrix}
\!\widetilde{r}_{a}[0,n] &  \!\!\!\!\!\!\!\widetilde{r}_{a}[1,n] & \!\!\!\!\!\!\cdots & \!\!\!\!\widetilde{r}_{a}[M_{\rm c}-1,n] \\
\!\widetilde{r}_{a}[1,n] & \!\!\!\!\!\!\!\widetilde{r}_{a}[2,n] & \!\!\!\!\!\!\cdots & \!\!\widetilde{r}_{a}[M_{\rm c},n] \\
\!\!\!\vdots &
\!\!\!\vdots &
\!\!\!\!\!\!\ddots &
\!\!\vdots \\
\widetilde{r}_{a}[M_{\rm p}-1,n] & \!\!\!\widetilde{r}_{a}[M_{\rm p},n] & \!\!\!\cdots & \!\!\widetilde{r}_{a}[M-1,n]
\end{bmatrix}
, \notag
\end{equation}
where $\widetilde r_a[l,n]$ is the $(l,n)$-th element of $\widetilde{\mathbf R}_{{\rm TF},a}$, $M_{\rm p}$ is the inner pencil parameter, and $M_{\rm c}=M-M_{\rm p}+1$. 
Stacking $\{\widetilde{\mathbf R}_n\}_{n=0}^{N-1}$ into block-Hankel form yields
\begin{equation}
\widetilde{\mathbf{R}}_{a} =
\begin{bmatrix}
\widetilde{\mathbf{R}}_{a}[0] & \widetilde{\mathbf{R}}_{a}[1] & \cdots & \widetilde{\mathbf{R}}_{a}[N_{\rm c}-1] \\
\widetilde{\mathbf{R}}_{a}[1] & \widetilde{\mathbf{R}}_{a}[2] & \cdots & \widetilde{\mathbf{R}}_{a}[N_{\rm c}] \\
\vdots & \vdots & \ddots & \vdots \\
\widetilde{\mathbf{R}}_{a}[N_{\rm p}-1] & \widetilde{\mathbf{R}}_{a}[N_{\rm p}] & \cdots & \widetilde{\mathbf{R}}_{a}[N-1]
\end{bmatrix},
\label{eq:doppler_direction_block_hankel}
\end{equation}
where $N_{\rm p}$ is the block pencil parameter, and $N_{\rm c}=N-N_{\rm p}+1$.

Since \eqref{eq:doppler_direction_block_hankel} is constructed from \eqref{eq:effective_RTF_model}, it contains the Doppler phase progressions of all  $P_a=\sum_{q=0}^{Q-1}P_{q,a}$ paths of all $Q$ users in the angular branch $a$. 
For paths $i'=0,\ldots,P_a-1$ within angular branch
$a$ that are not associated with individual users,
$z_{\kappa_{a,i'}}=e^{j2\pi\kappa_{a,i'}^{\mathrm{obs}}/N}$, $\ell_{a,i'}$ and $h_{a,i'}$ denote their observed Doppler pole, delay and effective path gain, respectively.
Ignoring noise and using \eqref{eq:effective_RTF_model}, we can decompose \eqref{eq:doppler_direction_block_hankel} as 
\begin{equation}
\widetilde{\mathbf R}_a
=
\left(
\mathbf V_{a,N_{\rm p}}
\odot
\overline{\mathbf B}_{a,M_{\rm p}}
\right)
\boldsymbol{\Xi}_a
\left(
\mathbf V_{a,N_{\rm c}}
\odot
\overline{\mathbf B}_{a,M_{\rm c}}
\right)^{\mathrm T},
\label{eq:MP_factorization}
\end{equation}
where $\boldsymbol{\Xi}_a = \operatorname{diag}\{h_{a,0}, \ldots, h_{a,P_a-1}\}$. The corresponding Khatri-Rao (KR) factor has the stacked structure
\begin{equation}
\!\!\mathbf {V}_{\!\!a,N_\beta}\!\!\odot\overline{\mathbf B}_{a,M_\beta}
\!\!=\!\!
\left[
\overline{\mathbf B}_{a,M_\beta}^{\rm T},
\overline{\mathbf Z}_a\overline{\mathbf B}_{a,M_\beta}^{\rm T},
\ldots,
\overline{\mathbf Z}_a^{N_\beta-1}\overline{\mathbf B}_{a,M_\beta}^{\rm T}
\!\right]^{\rm T}
\label{eq:KR_stacked_factors}
\end{equation}
with a dimension of ${M_\beta N_\beta\times P_a}$,
where $\overline{\mathbf Z}_a=\operatorname{diag}\{z_{\kappa_a,0},\ldots,z_{\kappa_a,P_a-1}\}$ is the Doppler-pole matrix. For $\beta \in \{{\rm c},{\rm p}\}$,
$\mathbf V_{a,N_\beta}$ and
$\overline{\mathbf B}_{a,M_\beta}$
retain the first $N_\beta$ and $M_\beta$ rows of
$\mathbf V_a=[\mathbf v_N(\kappa_{a,0}^{\mathrm{obs}}),\ldots,\mathbf v_N(\kappa_{a,P_a-1}^{\mathrm{obs}})]$ and $\overline{\mathbf B}_a=[\mathbf b_M(\ell_{a,0}),\ldots,\mathbf b_M(\ell_{a,P_a-1})]$, respectively.

Next, the right $\widetilde{\mathbf R}_{a,\mathrm{r}}$ and left pencil matrices $\widetilde{\mathbf R}_{a,\mathrm{l}}$ are formed by removing the first and last block columns of \eqref{eq:doppler_direction_block_hankel}, respectively, which can be represented as
\begin{align}
\widetilde{\mathbf R}_{a,\mathrm{l}}
&=
\left(
\mathbf V_{a,N_{\rm p}}\odot\overline{\mathbf B}_{a,M_{\rm p}}
\right)\boldsymbol{\Xi}_a
\left(
\mathbf V_{a,N_{\rm c}-1}\odot\overline{\mathbf B}_{a,M_{\rm c}}
\right)^{\mathrm T}, \label{eq:mp_left_pencil}\\
\widetilde{\mathbf R}_{a,\mathrm{r}}
&=
\left(
\mathbf V_{a,N_{\rm p}}\odot\overline{\mathbf B}_{a,M_{\rm p}}
\right)\!\boldsymbol{\Xi}_a
\overline{\mathbf Z}_a \!\!
\left(
\mathbf V_{a,N_{\rm c}-1}\odot\overline{\mathbf B}_{a,M_{\rm c}}
\right)^{\mathrm T}\!\!.\label{eq:mp_right_pencil}
\end{align}
In \eqref{eq:mp_right_pencil}, the $i'$-th diagonal entry
$z_{\kappa_{a,i'}}$ of $\overline{\mathbf Z}_a$ is the observed-Doppler shift
pole of path $i'$ and advances its phase progression by one block
column. To estimate these poles, we form the Doppler matrix pencil as $(\widetilde{\mathbf R}_{a,\mathrm r}
-\widetilde{\lambda}\widetilde{\mathbf R}_{a,\mathrm l})$, using \eqref{eq:mp_left_pencil} and \eqref{eq:mp_right_pencil}, the MP can be expressed as
\begin{equation}
\left(
\mathbf V_{a,N_{\rm p}}\!\odot\overline{\mathbf B}_{a,M_{\rm p}}
\!\right)
\boldsymbol{\Xi}_a\!\!
\left(\overline{\mathbf Z}_a\!-\widetilde{\lambda}\mathbf{I}_{P_a}\right)\!\!
\left(
\mathbf V_{a,N_{\rm c}-1}\odot\overline{\mathbf B}_{a,M_{\rm c}}
\right)\!^{\mathrm T}\!\!\!.
\label{eq:matrix_pencil_pole_form}
\end{equation}
The corresponding GEP is 
\begin{equation}
\left(\widetilde{\mathbf R}_{a,{\mathrm r}}-\widetilde{\lambda}\widetilde{\mathbf R}_{a,{\mathrm l}}\right)\widetilde{\mathbf{u}}=\mathbf{0},
\label{eq:matrix_pencil_GEP}
\end{equation}
where $\widetilde{\lambda}$ and $\widetilde{\mathbf u}$ denote the generalized eigenvalue and eigenvector of the Doppler MP, respectively. 
In the noiseless case, $\widetilde{\mathbf R}_{a,\mathrm l}$ and $\widetilde{\mathbf R}_{a,\mathrm r}$ both have rank $P_a$, and a solution of \eqref{eq:matrix_pencil_GEP} is a value of $\widetilde{\lambda}$ that reduces the rank of the corresponding MP $(\widetilde{\mathbf R}_{a,{\mathrm r}}-\widetilde{\lambda}\widetilde{\mathbf R}_{a,{\mathrm l}})$ below $P_a$.
Since the two KR factors have full column rank and $\boldsymbol{\Xi}_a$ is nonsingular, the MP rank is determined by the term $(\overline{\mathbf Z}_a-\widetilde{\lambda}\mathbf I_{P_a})$.
Its $i'$-th diagonal entry becomes zero when $\widetilde{\lambda}=z_{\kappa_{a,i'}}$, reducing the MP rank below $P_a$. For distinct observed-Doppler shift poles, the solutions of \eqref{eq:matrix_pencil_GEP} are therefore $\widetilde{\lambda}_{a,i'}=z_{\kappa_{a,i'}}$, for $i'=0,\ldots,P_a-1$.

In the presence of noise, as discussed in Section~\ref{sec:stage_angular_branch_separation}, we formulate the SVD-based reduced size pencil is 
\begin{equation}
\widetilde{\mathbf U}_{{\rm s},a}^{\mathrm H}\left(\widetilde{\mathbf R}_{a,\mathrm r}-\widetilde{\lambda}\widetilde{\mathbf R}_{a,\mathrm l}\right)\widetilde{\mathbf Q}_{{\rm s},a}=\widetilde{\mathbf U}_{{\rm s},a}^{\mathrm H}\widetilde{\mathbf R}_{a,\mathrm r}\widetilde{\mathbf Q}_{{\rm s},a}-\widetilde{\lambda}\widetilde{\boldsymbol{\Sigma}}_{{\rm s},a},
\label{eq:Doppler_reduced_MP}
\end{equation}
where $\boldsymbol{\Sigma}_{{\rm s},a}$ contains the largest $P_a$ singular values of $\widetilde{\mathbf R}_{a,\mathrm l}$ associated with the signal component, while $\widetilde{\mathbf U}_{{\rm s},a}$ and $\widetilde{\mathbf Q}_{{\rm s},a}$ contain the corresponding left and right singular vectors, respectively. 
The generalized eigenvalues of \eqref{eq:matrix_pencil_GEP} are equivalent to the eigenvalues of $\boldsymbol{\Sigma}_{{\rm s},a}^{-1}\mathbf U_{{\rm s},a}^{\mathrm H}\widetilde{\mathbf R}_{a,\mathrm r}\mathbf Q_{{\rm s},a}$, which provide the observed-Doppler estimates as
\begin{equation}
\widehat{\kappa}_{a,i'}^{\mathrm{obs}}
=
\left\langle
({N}/{2\pi})
\angle\!\left(\widehat z_{\kappa_a,i'}\right)
\right\rangle_N,
\ i'=0,\ldots,P_a-1.
\label{eq:Doppler_est_mp}
\end{equation}

\vspace{-0.3cm}
\subsection{Delay Estimation}

After Doppler shift estimation, $\widetilde{\mathbf R}_{{\rm TF},a}=\widetilde{\mathbf X}_{\rm f}^{\dagger}\widehat{\mathbf R}_{{\rm TF},a}$ is projected onto the estimated Doppler subspace to recover the delays. Using the estimated observed-Doppler shifts \eqref{eq:Doppler_est_mp}, we construct $\widehat{\mathbf V}_a$ with columns $\mathbf v_N(\widehat{\kappa}_{a,i'}^{\rm obs})$, for $i'=0,\ldots,P_a-1$. 
Then \eqref{eq:effective_RTF_model} can be expressed as $\widetilde{\mathbf R}_{{\rm TF},a} \approx \mathbf G_a\widehat{\mathbf V}_a^{\mathrm T} + \widetilde{\mathbf X}_{\rm f}^{\dagger}\widetilde{\mathbf W}$, where  $\mathbf G_a\in\mathbb C^{M\times P_a}$ contains the delay components corresponding to the columns of $\widehat{\mathbf V}_a$. 
Projecting $\widetilde{\mathbf R}_{{\rm TF},a}$ onto this Doppler subspace yields $\widehat{\mathbf G}_a =\widetilde{\mathbf R}_{{\rm TF},a}\widehat{\mathbf V}_a^{*}\left(\widehat{\mathbf V}_a^{\mathrm T}\widehat{\mathbf V}_a^{*}\right)^{-1}$.

In this projection, the $i'$-th column of
$\widehat{\mathbf G}_a$ is paired with
$\widehat{\kappa}_{a,i'}^{\rm obs}$ and estimates
$h_{a,i'}\mathbf b_M(\ell_{a,i'})$.
We use $\widehat g_a[l,i']$ to denote the $l$-th element of the $i'$-th column of $\widehat{\mathbf G}_a$. 
The adjacent-row products have the common phase relation $g_a[l+1,i']g_a^{*}[l,i']=|h_{a,i'}|^2e^{-j2\pi\ell_{a,i'}/M}$.
The delay is therefore estimated from the phase of the averaged products as
\begin{equation}
\widehat{\ell}_{a,i'}
=
\left\langle \!
-\frac{M}{2\pi}
\angle\!\left(\!
\frac{1}{M-1}
\sum_{l=0}^{M-2}
\widehat g_a[l+1,i']
\widehat g_a^{*}[l,i']\!
\right)\!
\right\rangle_M.
\label{eq:mp_delay_est}
\end{equation}

\subsection{User Association and Effective Path Gain Estimation}
\label{sec:stage_effective_gain_estimation}

With $P_{\rm tot}$ pairs of observed-Doppler and delay estimates across the $P_{\rm A}$ angular branches, we first associate these parameters with their corresponding users.
For branch $a$, the observed Doppler estimates are associated with the users as
\begin{equation}
\mathcal K_{q,a}
=
\left\{
\widehat\kappa_{a,i'}^{\rm obs}
\;\middle|\;
\widehat\kappa_{a,i'}^{\rm obs}
\in
[k_q-\kappa_{\max},\,k_q+\kappa_{\max}]
\right\}.
\label{eq:global_Doppler_set}
\end{equation}
For $\widehat\kappa_{a,i'}^{\rm obs}\in\mathcal K_{q,a}$, user association maps $i'\mapsto(i,q)$, where $i\in\mathcal P_{q,a}$ and preserves the paired estimates as $(\widehat\ell_{a,i'},\widehat\kappa_{a,i'}^{\rm obs})\mapsto(\widehat\ell_{i,q},\widehat\kappa_{i,q}^{\rm obs})$.
Thus, the exact Doppler shift is estimated as
\begin{equation}
\widehat{\kappa}_{i,q}
=
\widehat{\kappa}_{i,q}^{\rm obs}
-
k_q,
\quad
  \widehat{\kappa}_{i,q}^{\rm obs}\in \mathcal K_{q,a}.
\label{eq:user_Doppler_set}
\end{equation}
After user association, path $i$ of user $q$ inherits the AoA estimate of
its angular branch as $\widehat\phi_{i,q}=\widehat\phi_a$ for
$i\in\mathcal P_{q,a}$. 
Using \eqref{eq:MIMO_rx_vector_approx}, for path $i$ of user $q$, the corresponding dictionary atom of the estimate $\{\widehat{\phi}_{i,q},\widehat{\ell}_{i,q},\widehat{\kappa}_{i,q}\}$ is defined as
\begin{equation}
\widehat{\boldsymbol{\psi}}_{i,q} = 
\left[\left(
\boldsymbol{\Pi}^{\widehat{\ell}_{i,q}}
\widetilde{\boldsymbol{\Delta}}^{\widehat{\kappa}_{i,q}}
\right)
\widetilde{\mathbf s}_q\right] \otimes\mathbf{a}_{\rm r}(\widehat{\phi}_{i,q})\notag
\end{equation}
Stacking all $P_{\mathrm{tot}}$ atoms, we obtain the dictionary matrix 
\begin{equation}
\mathbf\Psi
=
\left[
\widehat{\boldsymbol\psi}_{0,0},
\ldots,
\widehat{\boldsymbol\psi}_{P_0-1,0},
\ldots,
\widehat{\boldsymbol\psi}_{P_{Q-1}-1,Q-1}
\right].
\label{eq:channel_gain_dictionary}
\end{equation}
Using \eqref{eq:channel_gain_dictionary}, assuming perfect channel parameter estimates, \eqref{eq:MIMO_rx_vector_approx} can be rewritten as $\mathbf{r}= \mathbf{\Psi}\mathbf{h} + \boldsymbol{\eta}$,
where $\mathbf{h} \in \mathbb{C}^{P_{\mathrm{tot}} \times 1}$ contains the channel gains of all paths. The LS estimate of the path gains is then obtained as $\widehat{\mathbf{h}}= (\mathbf{\Psi}^{\Hermitian}\mathbf{\Psi})^{-1} \mathbf{\Psi}^{\Hermitian}\mathbf{r}$.

%% file: sections/generalized_w_music.tex
Polynomial-based methods constitute another class of grid-independent parameter estimation techniques \cite{mp1995og}. 
Among these methods, root-MUSIC, \cite{mp_root_music_aoa}, estimates the parameters by finding the roots of a polynomial but it incurs high polynomial construction complexity. W-MUSIC alleviates this issue by approximating the polynomial coefficients with spectral samples on the unit circle \cite{og_w_r_music}. 
To compare our proposed MU-MP technique in Section~\ref{sec:proposed_mu_estimation} with polynomial-based methods, we generalize the single antenna, single-user W-MUSIC method in \cite{weighted_music_delay_Doppler_journal} to a multiuser MIMO setting. 
We refer to this generalized technique as MU-W-MUSIC.
In particular, we employ MU-PCP as the pilot sequence and use the same signal model and estimation sequence established in Section~\ref{sec:proposed_mu_estimation} and Fig.~\ref{fig:estimation_structure}.
\vspace{-0.4cm}

\subsection{AoA Estimation and Angular-Branch Separation}
\label{sec:root_music_aoa_alternative}

Using the same snapshots selection method as in Section~\ref{sec:stage_angular_branch_separation}, we form the spatial sample covariance matrix as $\overline{\mathbf C} = (1/NM_{\rm pcp}) \sum_{l=0}^{NM_{\rm pcp}-1}\overline{\mathbf{r}}[l]\overline{\mathbf{r}}^{\Hermitian}[l]$. For $P_{\rm A}<N_{\rm r}$, its eigendecomposition is $\overline{\mathbf C}
=
\overline{\mathbf E}_{\rm s}
\overline{\boldsymbol{\Lambda}}_{\rm s}
\overline{\mathbf E}_{\rm s}^{\rm H}
+
\overline{\mathbf E}_{\rm n}
\overline{\boldsymbol{\Lambda}}_{\rm n}
\overline{\mathbf E}_{\rm n}^{\rm H}$, where $\overline{\mathbf E}_{\rm s}$ contains the eigenvectors associated with the largest $P_{\rm A}$ eigenvalues, while $\overline{\mathbf E}_{\rm n}$ contains the remaining eigenvectors.

For the receive ULA, the AoA $\phi_a$ produces the spatial pole $z_{\phi_a}=e^{-j\pi\sin\phi_a}$. 
Projecting the steering vector onto the noise subspace, we form a polynomial whose $P_A$ roots provide AoA estimates.
Replacing $e^{-j\pi\sin\phi_a}$ with $z_{\phi_a}$ in \eqref{eq:spatial_steering_vector_rx},  the spatial polynomial is given by Chapter 9 of~\cite{van_tree_root_music}
\begin{align}
J_{\phi_a}(z_{\phi_a})
=
z_{\phi_a}^{N_{\rm r}-1}\mathbf a_{\rm r}^{\rm T}(z_{\phi_a}^{-1})
\overline{\mathbf E}_{\rm n}
\overline{\mathbf E}_{\rm n}^{\rm H}
\mathbf a_{\rm r}(z_{\phi_a}). \notag
\label{eq:AoA_RM_Laurent_polynomial}
\end{align}
We select the $P_{\rm A}$ roots inside and closest to the unit circle and denote them by $\{\widehat z_{\phi_a}\}_{a=0}^{P_{\rm A}-1}$. The corresponding AoAs are then estimated as
\begin{equation}
\widehat\phi_a
=
\arcsin\!\left(
-{\angle\widehat z_{\phi_a}}/{\pi}
\right),
\quad
a=0,\ldots,P_{\rm A}-1.
\label{eq:AoA_RM_estimate}
\end{equation}
From \eqref{eq:AoA_RM_estimate}, we construct $\widehat{\mathbf A}_{\rm r}$ and apply the ZF projection in \eqref{eq:ZF_projection} followed by a domain transformation, yielding the TF receive signals in \eqref{eq:effective_RTF_model} for each angular branch. 

\vspace{-0.3cm}
\subsection{Doppler Estimation}

Within each angular branch, the generalization of single user W-MUSIC in \cite{weighted_music_delay_Doppler_journal} requires the Doppler modes of different users to remain distinguishable in the signal subspace and produce resolvable roots.
One possibility is to separate the users through the filter bank in \cite{mu_pcp} and apply W-MUSIC to each user independently. Such separation, however, can discard useful pilot energy.  
Instead, we exploit MU-PCP Doppler-domain user multiplexing, under which the observed Doppler shifts of paths $(i,q)$ and $(j,p)$ from different users $q\neq p$ are separated by $|\kappa_{i,q}^{\rm obs}-\kappa_{j,p}^{\rm obs}| \geq |k_q-k_p|-2\kappa_{\max}>0$. 
Their Doppler modes therefore remain distinguishable in a common signal subspace without user separation.
The corresponding noise subspace defines a common null polynomial for the joint Doppler shifts estimation of all users. Hence, in the following, we form Doppler null polynomial.

In the $a$-th angular branch, we apply spatial smoothing to $\widehat{\mathbf R}_{{\rm TF},a}$ in \eqref{eq:effective_RTF_model} to generate multiple snapshots. 
$M_{\rm w}\leq M$ and $N_{\rm w}\leq N$ are the numbers of frequency-dimension rows and consecutive time-dimension columns in each smoothing window, respectively.
For $j=0,\ldots,N-N_{\rm w}$, the $j$-th snapshot $\widehat{\mathbf r}_{a,j}$ is obtained by vectorizing the submatrix formed by the first $M_{\rm w}$ rows and columns $j,\ldots,j+N_{\rm w}-1$ of $\widehat{\mathbf R}_{{\rm TF},a}$.
Consecutively, the DD domain sample covariance matrix is obtained as $\widehat{\mathbf{C}}_a = ({1}/(N-N_{\rm w}+1))\sum_{j=0}^{N-N_{\rm w}} \widehat{\mathbf r}_{a,j} \widehat{\mathbf r}_{a,j}^{\Hermitian}$. The eigendecomposition of $\widehat{\mathbf{C}}_a$ gives the common noise subspace $\mathbf{E}_{a,{\rm n}}$ for $Q$ users, by excluding the eigenvectors associated with the dominant $P_a$ eigenvalues. 
We define the effective noise-subspace projection matrix for the angular branch $a$ as $\mathbf{E}_{a,\mathrm{eff}} = (\mathbf I_{N_{\rm w}}\otimes\widetilde{\mathbf X}_{{\rm f},{\rm w}})^\Hermitian
\mathbf{E}_{a,{\rm n}}\mathbf{E}_{a,{\rm n}}^\Hermitian
(\mathbf I_{N_{\rm w}}\otimes\widetilde{\mathbf X}_{{\rm f},{\rm w}})$, where $\widetilde{\mathbf X}_{{\rm f},{\rm w}}\in\mathbb C^{M_{\rm w}\times M_{\rm w}}$ contains the first $M_{\rm w}$ diagonal entries of $\widetilde{\mathbf X}_{\rm f}$. The Doppler null-spectrum matrix is constructed as
\begin{equation}
\mathbf{D}_a(z_{\kappa_a})\! = \! (\mathbf{v}_{N_{\rm w}}(z_{\kappa_a})\otimes \mathbf{I}_{M_{\rm w}})^\Hermitian
\mathbf{E}_{a,\mathrm{eff}}
(\mathbf{v}_{N_{\rm w}}(z_{\kappa_a})\otimes \mathbf{I}_{M_{\rm w}}), \!\! 
\label{eq:Doppler_null_spec}
\end{equation}
where $\mathbf v_{N_{\rm w}}(z_{\kappa_a})$ is obtained by substituting $z_{\kappa_a}=e^{j2\pi{\kappa_a^{\rm obs}}/N}$ into \eqref{eq:doppler_steering_vec_N} and retaining its first $N_{\rm w}$ entries. 

The determinant
\begin{equation}
J_{\kappa_a}(z_{\kappa_a}) = \operatorname{det}[\mathbf{D}_a(z_{\kappa_a})] =0
\label{eq:root_music_polynomial}
\end{equation}
defines the Doppler null polynomial, whose roots $\widehat{z}_{\kappa_a}$ provide the estimates of the observed Doppler shifts for all propagation paths in the angular branch $a$.
To reduce the polynomial-construction complexity without performing a 2-dimensional search across the DD grid, W-MUSIC takes a spectral sampling approach which is a one dimensional search \cite{og_w_r_music,weighted_music_delay_Doppler_journal}. In particular, W-MUSIC
approximates the polynomial coefficients by evaluating \eqref{eq:root_music_polynomial} at $S$ equally spaced points $z_{\kappa_a,m}=e^{j\omega_m},\ m=0,\ldots,S-1$ on the unit circle, with $\omega_m \in [-\pi,\pi)$.

We define the spectral sample vector and polynomial coefficient vector as $\mathbf{d}_a = [J_{\kappa_a}(z_{\kappa_a,0}), \ldots, J_{\kappa_a}(z_{\kappa_a,S-1})]^{\rm T}$ and $\mathbf f_a=[f_{a,-G},\ldots,f_{a,G}]^{\rm T}$, respectively, where $G$ is the order of the polynomial in \eqref{eq:root_music_polynomial}. Polynomial coefficients can be approximated as $\mathbf{d}_a \approx\boldsymbol{\Omega}\mathbf{f}_a,$ where 
$\boldsymbol{\Omega} \in \mathbb{C}^{S \times (2G+1)}$ with its $(m,g)$-th entry being $e^{j\omega_m(g-G)}$. The weighted least squares (WLS) solution of the coefficient vector is obtained as $\widehat{\mathbf{f}}_a = (\boldsymbol{\Omega}^{\Hermitian}\mathbf{\Gamma}_a\boldsymbol{\Omega})^{-1}
\boldsymbol{\Omega}^{\Hermitian}\mathbf{\Gamma}_a\mathbf{d}_a$, where $\boldsymbol{\Gamma}_a=\operatorname{diag}(\gamma_{a,0},\ldots,\gamma_{a,S-1})$, $\gamma_{a,m} \!=\! {1}/({|J_{\kappa_a}(z_{\kappa_a, m})|+\epsilon})$ and $\epsilon>0$ is a small constant used for numerical stability. This yields a low-order approximation of the Doppler polynomial in \eqref{eq:root_music_polynomial} as
\begin{equation}
    \widehat{J}_{\kappa_a}(z_{\kappa_a}) = \sum_{g=-G}^{G} \widehat{f}_{a,g}z_{\kappa_a}^{g}.
    \label{eq:Doppler_polynomial_approx}
\end{equation}
Next, we select the $P_a$ roots $\widehat{z}_{\kappa_a,i'}$ of \eqref{eq:Doppler_polynomial_approx} that lie inside and are closest to the unit circle, for $i'=0,\ldots,P_a-1$ and we find the corresponding observed-Doppler estimates as
\begin{equation}
    \widehat{\kappa}_{a,i'}^{\mathrm{obs}} =\left\langle
({N}/{2\pi})
\angle\!\left(\widehat z_{\kappa_a,i'}\right)
\right\rangle_N.
\end{equation}
\subsection{Delay Estimation}

For the $i'$-th observed-Doppler root $\widehat z_{\kappa_a,i'}$ in the $a$-th angular branch, the corresponding delay polynomial is constructed as
\begin{equation}
J_{\ell_a}(z_{\ell_a})
=
\mathbf{b}_{M_{\rm w}}^{\Hermitian}(z_{\ell_a})\,
\mathbf{D}_a(\widehat{z}_{\kappa_a, i'})\,
\mathbf{b}_{M_{\rm w}}(z_{\ell_a}),
\label{eq:delay_polynomial}
\end{equation}
where $\mathbf{b}_{M_{\rm w}}(z_{\ell_a})$ is obtained by substituting $z_{\ell_a} = e^{j \frac{2\pi}{M}\ell_a}$ into \eqref{eq:delay_steering_vec_M} and retaining its first $M_{\rm w}$ entries. We select the root $\widehat{z}_{\ell_{i,q}}$ as the root of \eqref{eq:delay_polynomial} that lies inside and closest to the unit circle, and the delay estimation is
\begin{equation}
\widehat{\ell}_{a}
=
\left\langle
-{M}/({2\pi})\angle(\widehat{z}_{\ell_{a}})
\right\rangle_M.
\label{eq:delay_root_per_user}
\end{equation}
The subsequent user association and path gain estimation are following the same steps as described in Section~\ref{sec:stage_effective_gain_estimation}.

%% file: sections/estimation_refinement.tex
Sections~\ref{sec:proposed_mu_estimation} and \ref{sec:mu_w_music} obtain grid-independent and near-grid-independent parameter estimates using MU-MP and MU-W-MUSIC, respectively, under the 2D separable exponential model in \eqref{eq:effective_RTF_model}. This model follows from the approximation in \eqref{eq:equivalent_ici_free_Doppler}, which replaces the fast-time Doppler steering vector $\mathbf v_M(\kappa_{i,q})$ with an all-ones vector. To reconcile these estimates with the complete Doppler model, in this section, we propose to jointly refine the delay, physical Doppler and effective gain using a Gauss-Newton (GN) refinement based on a first-order Taylor expansion.
\vspace{-0.2cm}
\subsection{Complete Doppler Receive Signal Model}
The TF-domain temporal contribution of path $i$ from user $q$ using the complete Doppler modulation matrix \eqref{eq:doppler_steering_vec} is 
\begin{align}
    \mathbf{r}_{{\rm TF},i,q} &=h_{i,q}\left(\mathbf I_N\otimes\mathbf F_M\right) 
\boldsymbol\Pi^{\ell_{i,q}}
\boldsymbol\Delta^{\kappa_{i,q}}\widetilde{\mathbf s}_q \notag\\
&=
h_{i,q}\mathbf v_N(\kappa_{i,q}^{\rm obs})
\otimes
\widetilde{\mathbf b}(\ell_{i,q},\kappa_{i,q}),
\label{eq:complete_RTF}
\end{align}
where $\widetilde{\mathbf b}(\ell_{i,q},\kappa_{i,q})
=\widetilde{\mathbf B}^{\ell_{i,q}}
\mathbf F_M
\operatorname{diag}\{\mathbf v_M(\kappa_{i,q})\}
\widetilde{\mathbf x}$ is the effective delay steering vector containing the fast-time Doppler steering vector $\mathbf v_M(\kappa_{i,q})$ defined in \eqref{eq:doppler_steering_vec_M}, $\widetilde{\mathbf B}^{\ell_{i,q}} =\operatorname{diag}\{\mathbf b_M(\ell_{i,q})\}$, and 
$\widetilde{\mathbf x}
=
\frac{1}{\sqrt N}
[x_{\rm zc}[M_{\rm zc}-M_{\rm cp}],\ldots,
x_{\rm zc}[M_{\rm zc}-1],
x_{\rm zc}[0],\ldots,
x_{\rm zc}[M_{\rm zc}-1],
\mathbf 0_{M-M_{\rm pcp}}^{\rm T}]^{\rm T}
\in\mathbb C^{M\times1}$
contains the zero-padded MU-PCP sequence defined in \eqref{eq:pcp_structure}.
The complete space-time-frequency (STF) receive signal is
\begin{align}
    \mathbf{r}_\mathrm{STF} 
    & = \sum_{q=0}^{Q-1}
\sum_{i=0}^{P_q-1}
\boldsymbol{\mu}(\boldsymbol{\theta}_{i,q})
+
\widetilde{\boldsymbol \eta} 
    \label{eq:MIMO_received_vector_stf},
\end{align}
where
\begin{equation}
\boldsymbol{\mu}(\boldsymbol{\theta}_{i,q})
=h_{i,q}
\mathbf v_N(\kappa_{i,q}^{\rm obs})
\otimes
\widetilde{\mathbf b}(\ell_{i,q},\kappa_{i,q})
\otimes
\mathbf a_{\rm r}(\phi_{i,q}),
\label{eq:parameter_vector}
\end{equation}
is the corresponding STF-domain mean vector and $\boldsymbol{\theta}_{i,q}=[\phi_{i,q},\ell_{i,q},\kappa_{i,q},
\Re\{h_{i,q}\},
\Im\{h_{i,q}\}]^{\rm T}$ is the unknown parameter vector of path $i$ for user $q$.
\vspace{-0.2cm}
\subsection{First-order Taylor Expansion}\label{sec:first_order_Taylor_expansion}

Because the approximation in \eqref{eq:equivalent_ici_free_Doppler} changes the temporal Doppler response but not the spatial steering factor, we fix $\phi_{i,q}=\widehat{\phi}_{i,q}$ and refine the delays, Doppler shifts, and effective path gains. For path $i$ of user $q$, the initial parameter vector is
\(
\widehat{\boldsymbol{\xi}}_{i,q}
=[\widehat{\ell}_{i,q},
\widehat{\kappa}_{i,q},
\Re\{\widehat{h}_{i,q}\},
\Im\{\widehat{h}_{i,q}\}]^{\rm T}
\).
The refined parameter vector is expressed as $\boldsymbol{\xi}_{i,q}=\widehat{\boldsymbol{\xi}}_{i,q}+
\Delta\boldsymbol{\xi}_{i,q}$,
where
\(
\Delta\boldsymbol{\xi}_{i,q}
=
[
\Delta\ell_{i,q},
\Delta\kappa_{i,q},
\Re\{\Delta h_{i,q}\},
\Im\{\Delta h_{i,q}\}
]^{\rm T}
\)
denotes the local parameter refinement vector. The first-order Taylor expansion of \eqref{eq:MIMO_received_vector_stf} around $\widehat{\boldsymbol{\xi}}_{i,q}$ is
\begin{equation}
\boldsymbol{\mu}
(
{\boldsymbol{\xi}}_{i,q}
)
\approx\;
\boldsymbol{\mu}
(
\widehat{\boldsymbol{\xi}}_{i,q}
)
+
\boldsymbol{\Phi}_{i,q}
\Delta\boldsymbol{\xi}_{i,q},
\label{eq:GN_taylor_expansion}
\end{equation}
where 
\begin{equation}
\boldsymbol{\Phi}_{i,q}
=
\left[
\frac{\partial\boldsymbol{\mu}}{\partial\ell_{i,q}},
\frac{\partial\boldsymbol{\mu}}{\partial\kappa_{i,q}},
\frac{\partial\boldsymbol{\mu}}{\partial\Re\{h_{i,q}\}},
\frac{\partial\boldsymbol{\mu}}{\partial\Im\{h_{i,q}\}}
\right].
\label{eq:GN_Jacobian}
\end{equation}
For brevity, we define
\(
\mathbf v_N
\triangleq
\mathbf v_N(\kappa_{i,q}^{\rm obs})
\) and 
\(
\widetilde{\mathbf b}
\triangleq
\widetilde{\mathbf b}(\ell_{i,q},\kappa_{i,q})
\). All four derivative columns of \eqref{eq:GN_Jacobian} are evaluated at
$\widehat{\boldsymbol{\xi}}_{i,q}$ under the fixed AoA
$\widehat{\phi}_{i,q}$. The derivative with respect to the delay is
\begin{equation}
\frac{\partial\boldsymbol{\mu}}
{\partial\ell_{i,q}}
=
h_{i,q}
\left[
\mathbf v_N
\otimes
\frac{\partial\widetilde{\mathbf b}}
{\partial\ell_{i,q}}
\right]
\otimes
\mathbf a_{\rm r}(\phi_{i,q}),
\label{eq:CRLB_delay_derivative}
\end{equation}
where ${\partial\widetilde{\mathbf b}}/{\partial\ell_{i,q}}
=-j({2\pi}/{M})\mathbf\Lambda_M\widetilde{\mathbf b}$ and $\mathbf\Lambda_M=\operatorname{diag}\{0,\ldots,M-1\}$.
The derivative with respect to the Doppler shift is
\begin{equation}
\frac{\partial\boldsymbol{\mu}}
{\partial\kappa_{i,q}}
=
h_{i,q}
\left[
\frac{\partial\mathbf v_N}
{\partial\kappa_{i,q}}
\otimes
\widetilde{\mathbf b}
+
\mathbf v_N
\otimes
\frac{\partial\widetilde{\mathbf b}}
{\partial\kappa_{i,q}}
\right]
\otimes
\mathbf a_{\rm r}(\phi_{i,q}),
\label{eq:CRLB_doppler_derivative}
\end{equation}
where ${\partial\widetilde{\mathbf b}}/{\partial\kappa_{i,q}}
=j({2\pi}/{MN})
\widetilde{\mathbf B}^{\ell_{i,q}}
\mathbf F_M \mathbf\Lambda_M
\operatorname{diag}\{\mathbf v_M(\kappa_{i,q})\}
\widetilde{\mathbf x}$, ${\partial\mathbf v_N}/{\partial\kappa_{i,q}}
=j({2\pi}/{N})\mathbf\Lambda_N\mathbf v_N$ and $\mathbf\Lambda_N=\operatorname{diag}\{0,\ldots,N-1\}$.
The derivatives with respect to the real and imaginary parts of the effective path gain, respectively, are
\begin{align}
\frac{\partial\boldsymbol{\mu}}
{\partial\Re\{h_{i,q}\}}
=
\left[\mathbf v_N\otimes\widetilde{\mathbf b}\right]
\otimes
\mathbf a_{\rm r}(\phi_{i,q}),
\\
\frac{\partial\boldsymbol{\mu}}
{\partial\Im\{h_{i,q}\}}
=
j\, 
\left[\mathbf v_N\otimes\widetilde{\mathbf b}\right]
\otimes
\mathbf a_{\rm r}(\phi_{i,q}).
\label{eq:CRLB_gain_derivative}
\end{align}

\subsection{Gauss-Newton Parameter Refinement}

We construct \eqref{eq:GN_Jacobian} for each path independently and concatenate the $P_{\rm tot}$ blocks to obtain the refinement dictionary as $\mathbf{\Phi}_{\rm ref}=[\boldsymbol{\Phi}_{0,0},\ldots,\boldsymbol{\Phi}_{P_0-1,0},\ldots,\boldsymbol{\Phi}_{P_{Q-1}-1,Q-1}]$.
Accordingly, the STF-domain received signal can be written in the GN linearized form \cite{GN_refinement_textbook}
\begin{equation}
\mathbf r_{\rm STF}
\approx
\widehat{\mathbf r}_{\rm STF}
+
\mathbf{\Phi}_{\rm ref}\boldsymbol{\chi}
+
\widetilde{\boldsymbol{\eta}},
\label{eq:GN_linear_model}
\end{equation}
where \(\widehat{\mathbf r}_{\rm STF}\)
is the reconstructed received signal from the estimated parameters obtained in Sections~\ref{sec:proposed_mu_estimation} and~\ref{sec:mu_w_music} using \eqref{eq:MIMO_received_vector_stf}, and $\boldsymbol{\chi}
=
[\Delta\boldsymbol{\xi}_{0,0}^{\rm T},
\ldots,
\Delta\boldsymbol{\xi}_{P_0-1,0}^{\rm T},
\ldots,
\Delta\boldsymbol{\xi}_{P_{Q-1}-1,Q-1}^{\rm T}]^{\rm T}
$ is the parameter refinement vector. Defining $\Delta\mathbf r=\mathbf r_{\rm STF}-\widehat{\mathbf r}_{\rm STF}$, we estimate $\boldsymbol{\chi}$ by solving
\begin{equation}
\widehat{\boldsymbol{\chi}}
=
\arg\min_{\boldsymbol{\chi}}
\left\|
\Delta\mathbf r-\mathbf{\Phi}_{\rm ref}\boldsymbol{\chi}
\right\|_2^2
+
\lambda\left\|\boldsymbol{\chi}\right\|_2^2,
\label{eq:GN_LS}
\end{equation}
where $\lambda$ is the regularization factor chosen according to the noise power. The corresponding regularized GN solution is
\begin{equation}
\widehat{\boldsymbol{\chi}}
=
\left(
\Re\{\mathbf{\Phi}_{\rm ref}^{\rm H}\mathbf{\Phi}_{\rm ref}\}
+\lambda\mathbf I_{4P_{\rm tot}}
\right)^{-1}
\Re\{\mathbf{\Phi}_{\rm ref}^{\rm H}\Delta\mathbf r\},
\label{eq:GN_solution}
\end{equation}
and the refined parameter vector is obtained as
$\widehat{\boldsymbol{\xi}}_{\rm ref}
=
\widehat{\boldsymbol{\xi}}+\widehat{\boldsymbol{\chi}}$, where $\widehat{\boldsymbol{\xi}}_{\rm ref}
=
[\widehat{\boldsymbol{\xi}}_{{\rm ref},{0,0}}^{\rm T},\ldots,
\widehat{\boldsymbol{\xi}}_{{\rm ref},{P_{Q-1}-1,Q-1}}^{\rm T}]^{\rm T}$
and
$\widehat{\boldsymbol{\xi}}
=
[\widehat{\boldsymbol{\xi}}_{0,0}^{\rm T},\ldots,
\widehat{\boldsymbol{\xi}}_{P_{Q-1}-1,Q-1}^{\rm T}]^{\rm T}$.

%% file: sections/bounds_crlb.tex
In this section, we derive the CRLB for the proposed MIMO multiuser OTFS channel parameter estimation framework. We first derive the CRLB for the joint delay, Doppler, AoA, and effective channel gain estimation problem. 
Subsequently, we establish the relationship between the proposed GN refinement and the derived CRLB.
Under the first-order approximation, we show that the GN refinement asymptotically satisfies the efficient estimator condition.

\subsection{CRLB for Delay-Doppler-angular Parameter Estimation}

We stack the parameter vectors $\boldsymbol{\theta}_{i,q}$ defined in \eqref{eq:parameter_vector} of all $P_{\rm tot}$ propagation paths into $\boldsymbol{\Theta}
=
[\boldsymbol{\theta}_{0}^{\mathrm T},
\cdots,
\boldsymbol{\theta}_{P_{\rm tot}-1}^{\mathrm T}]^{\mathrm T}$,
and define ${\boldsymbol{\mu}}_{\rm agg}(\boldsymbol{\Theta})
\!=\!\!
\sum_{q=0}^{Q-1}\sum_{i\in \mathcal{P}_q}
\boldsymbol{\mu}(\boldsymbol{\theta}_{i,q})$
as the aggregate STF-domain mean vector. Under the circularly symmetric complex Gaussian noise assumption, the likelihood function is
\begin{equation}
p(\mathbf r_{\rm STF}\mid\boldsymbol{\Theta})
=
\frac{
\exp\!\left(
-\|\mathbf r_{\rm STF}
-{\boldsymbol{\mu}}_{\rm agg}(\boldsymbol{\Theta})\|_2^2/\sigma^2
\right)}
{(\pi\sigma^2)^{MNN_r}}.
\label{eq:CRLB_likelihood}
\end{equation}
For the complex Gaussian observation model \eqref{eq:CRLB_likelihood}, the Fisher information matrix (FIM) associated with path $i$ of user $q$ is $\mathbf J(\boldsymbol{\theta}_{i,q})
=
\frac{2}{\sigma^2}
\Re
\left\{
\mathbf G_{i,q}^{\mathrm H}
\mathbf G_{i,q}
\right\}$ \cite{kay_crlb_1993},
where
\begin{equation}
\mathbf G_{i,q}
=
\left[
\frac{\partial\boldsymbol{\mu}}{\partial\phi_{i,q}},
\frac{\partial\boldsymbol{\mu}}{\partial\ell_{i,q}},
\frac{\partial\boldsymbol{\mu}}{\partial\kappa_{i,q}},
\frac{\partial\boldsymbol{\mu}}{\partial\Re\{h_{i,q}\}},
\frac{\partial\boldsymbol{\mu}}{\partial\Im\{h_{i,q}\}}
\right]
\label{eq:Jacobian_crlb}
\end{equation}
is the Jacobian matrix of the noiseless received signal with respect to $\boldsymbol{\theta}_{i,q}$. Notice the last four columns of \eqref{eq:Jacobian_crlb} are the same as those in \eqref{eq:GN_Jacobian}, and their expressions are given in \eqref{eq:CRLB_delay_derivative}-\eqref{eq:CRLB_gain_derivative}. The derivative with respect to the AoA is
\begin{equation}
\frac{\partial\boldsymbol{\mu}}
{\partial\phi_{i,q}}
=
h_{i,q}
\left[\mathbf v_N\otimes\widetilde{\mathbf b}\right]
\otimes
\frac{\partial\mathbf a_{\rm r}(\phi_{i,q})}
{\partial\phi_{i,q}},
\label{eq:CRLB_AoA_derivative}
\end{equation}
with ${\partial\mathbf a_{\rm r}(\phi_{i,q})}/{\partial\phi_{i,q}}
=
-j\pi\cos(\phi_{i,q})
\mathbf{\Lambda}_{N_{\rm r}}
\mathbf a_{\rm r}(\phi_{i,q})$ and $\mathbf{\Lambda}_{N_{\rm r}}=\operatorname{diag}\{0,\ldots,N_{\rm r}-1\}$. 
Hence, the corresponding CRLB matrix for path $i$ of user $q$ is
$\mathbf C_{\rm CRLB}(\boldsymbol{\theta}_{i,q})
=
\mathbf J^{-1}(\boldsymbol{\theta}_{i,q})$.

Let $\theta_{i,q}[m]$ denote the $m$-th entry of $\boldsymbol{\theta}_{i,q}$ and $C_{{\rm CRLB},i,q}[m,n]$ denote the $(m,n)$-th entry of $\mathbf C_{\rm CRLB}(\boldsymbol{\theta}_{i,q})$, where $m,n=0,\ldots,4$.
For $n=m$, the CRLB-based root mean square error (RMSE) of $\theta_{i,q}[m]$ is
\begin{equation}
{\rm RMSE}_{\theta[m],{\rm CRLB}}
=
\sqrt{
\frac{1}{P_{\rm tot}}
\sum_{q=0}^{Q-1}
\sum_{i=0}^{P_q-1}
C_{{\rm CRLB},i,q}[m,m]
}.
\label{eq:CRLB_scalar_RMSE}
\end{equation}
For the complex effective path gain, the CRLB-based RMSE is
$
{\rm RMSE}_{h,{\rm CRLB}}
=
\sqrt{
{\rm RMSE}_{\theta[3],{\rm CRLB}}^2
+
{\rm RMSE}_{\theta[4],{\rm CRLB}}^2
}$.

\vspace{-0.2cm}

\subsection{Relationship Between the Gauss-Newton Refinement and the CRLB}

Comparing \eqref{eq:GN_Jacobian} with \eqref{eq:Jacobian_crlb}, one may notice that the local GN refinement matrix is the Jacobian matrix associated with the refinement parameter set $\boldsymbol{\xi}_{i,q}$.
We use ${\boldsymbol{\mu}}_{\rm agg}(\boldsymbol{\xi})
=
\sum_{q=0}^{Q-1}\sum_{i\in \mathcal{P}_q}
\boldsymbol{\mu}(\boldsymbol{\xi}_{i,q}|\phi_{i,q} = \widehat{\phi}_{i.q})$ to denote
the aggregate mean vector with the AoAs fixed at their initial estimates.

The gradient of the log-likelihood function in
\eqref{eq:CRLB_likelihood} yields the score function for $\boldsymbol{\xi}$ based on $\mathbf r_{\rm STF}$
\begin{equation}
\nabla{\ln p}(\mathbf r_{\rm STF};\boldsymbol{\xi})
=
\frac{2}{\sigma^2}
\Re\left\{
\mathbf{\Phi}_{\rm ref}^{\rm H}
\left[
\mathbf r_{\rm STF}
-
{\boldsymbol{\mu}}_{\rm agg}(\boldsymbol{\xi})
\right]
\right\}.
\label{eq:score_CRLB}
\end{equation}
For the true parameter vector $\boldsymbol{\xi}$, \eqref{eq:score_CRLB} satisfies
$\nabla{\ln p}(\mathbf r_{\rm STF};\boldsymbol{\xi})
=
{2}/{\sigma^2}
\Re\left\{
\mathbf{\Phi}_{\rm ref}^{\rm H}
\widetilde{\boldsymbol{\eta}}
\right\}$, and the FIM is 
\begin{align}
\mathbf J(\boldsymbol{\xi})
& =
\mathbb E\left\{
\nabla{\ln p}(\mathbf r_{\rm STF};\boldsymbol{\xi})
\nabla{\ln p}^{\rm T}(\mathbf r_{\rm STF};\boldsymbol{\xi})
\right\} \notag \\
& =
{2}/{\sigma^2}
\Re\left\{
\mathbf{\Phi}_{\rm ref}^{\rm H}
\mathbf{\Phi}_{\rm ref}
\right\}.
\label{eq:GN_FIM_CRLB}
\end{align}
\begin{table*}[t]
\centering
\caption{Approximate dominant CMs per angular branch for DD estimation}
\label{tab:complexity_comparison}
\setlength{\tabcolsep}{4pt}
\renewcommand{\arraystretch}{1.15}
\resizebox{\textwidth}{!}{%
\begin{tabular}{cclcc}
\hline\hline
\textbf{Technique}
& \textbf{Processing stage}
& \multicolumn{1}{c}{\textbf{Dominant CM estimate}}
& \(\boldsymbol{P_a=12}\)
& \(\boldsymbol{P_a=16}\) \\
\hline

MU-MP
& SVD
& $2\!\left(M_{\rm p}N_{\rm p}[M_{\rm c}(N_{\rm c}-1)]^2
+[M_{\rm c}(N_{\rm c}-1)]^3\right)$
& $2.55\times10^{7}$
& $2.55\times10^{7}$ \\

& Doppler estimation
& $P_aM_{\rm p}N_{\rm p}M_{\rm c}(N_{\rm c}-1)
+P_a^2M_{\rm c}(N_{\rm c}-1)+P_a^3$
& $9.71\times10^{5}$
& $1.31\times10^{6}$ \\

& Delay estimation
& $MNP_a+NP_a^2+P_a^3$
& $3.55\times10^{4}$
& $5.32\times10^{4}$ \\

\cline{2-5}
& \textbf{Total}
& ~
& $\mathbf{2.65\times10^{7}}$
& $\mathbf{2.69\times10^{7}}$ \\

\hline

MU-W-MUSIC
& Spatial smoothing and EVD
& $(N-N_{\rm w}+1)(M_{\rm w}N_{\rm w})^2
 +(M_{\rm w}N_{\rm w})^3$
& $3.74\times10^{7}$
& $3.74\times10^{7}$ \\

& Doppler estimation
& $SM_{\rm w}(M_{\rm w}N_{\rm w})^2
 +(2G+1)^3+G^3$
& $2.11\times10^{8}$
& $2.11\times10^{8}$ \\

& Delay estimation
& $P_aM_{\rm w}(M_{\rm w}N_{\rm w})^2$
& $1.97\times10^{7}$
& $2.62\times10^{7}$ \\

\cline{2-5}
& \textbf{Total}
& ~
& $\mathbf{2.68\times10^{8}}$
& $\mathbf{2.75\times10^{8}}$ \\

\hline\hline
\end{tabular}%
}
\par\smallskip
{\footnotesize\raggedright Numerical entries use $M=32$, $N=64$, $M_{\rm p}=30$, $M_{\rm w}=16$, $N_{\rm p}=N_{\rm w}=20$, $S=128$, and $G=51$.\par}
\vspace{-0.4cm}
\end{table*}
An unbiased estimator attains the CRLB when it satisfies the equality
condition \cite{kay_crlb_1993}
\begin{equation}
\widehat{\boldsymbol{\xi}}_{\rm ref}
-
\boldsymbol{\xi}
=
\mathbf J^{-1}(\boldsymbol{\xi})
\nabla{\ln p}(\mathbf r_{\rm STF};\boldsymbol{\xi}).
\label{eq:GN_efficiency_CRLB}
\end{equation}
Substituting \eqref{eq:score_CRLB} and
\eqref{eq:GN_FIM_CRLB} into the right-hand side of
\eqref{eq:GN_efficiency_CRLB} gives
\begin{equation}
\mathbf J^{-1}(\boldsymbol{\xi})
\mathbf s(\mathbf r_{\rm STF};\boldsymbol{\xi})
=
\left(
\Re\left\{
\mathbf{\Phi}_{\rm ref}^{\rm H}
\mathbf{\Phi}_{\rm ref}
\right\}
\right)^{-1}
\Re\left\{
\mathbf{\Phi}_{\rm ref}^{\rm H}
\widetilde{\boldsymbol{\eta}}
\right\}.
\label{eq:GN_CRLB_bridge}
\end{equation}
We set $\lambda=0$ and substitute \eqref{eq:GN_linear_model} into
\eqref{eq:GN_solution} to obtain
\begin{equation}
\widehat{\boldsymbol{\xi}}_{\rm ref}
-
\boldsymbol{\xi}
\approx
\left(
\Re\left\{
\mathbf{\Phi}_{\rm ref}^{\rm H}
\mathbf{\Phi}_{\rm ref}
\right\}
\right)^{-1}
\Re\left\{
\mathbf{\Phi}_{\rm ref}^{\rm H}
\widetilde{\boldsymbol{\eta}}
\right\}.
\label{eq:GN_error_CRLB}
\end{equation}
We notice that the right-hand sides of \eqref{eq:GN_error_CRLB} and \eqref{eq:GN_CRLB_bridge} are equivalent.
At high SNR, the Taylor approximation \eqref{eq:GN_taylor_expansion} becomes accurate for sufficiently close initial estimates, while the noise dependent regularization factor
$\lambda$ approaches zero. The GN error in \eqref{eq:GN_error_CRLB} then approaches the equality condition in \eqref{eq:GN_efficiency_CRLB}.
Therefore, the refined delay, physical Doppler and effective path gain estimates asymptotically attain their CRLBs.

%% file: sections/complexity.tex
In this section, we analyze the computational cost of MU-MP and MU-W-MUSIC in terms of the number of complex multiplications (CMs). The classical MP and root-MUSIC complexity expressions are well established for AoA estimation \cite{mp1995og, mp_root_music_aoa}, and estimates from both methods go through the same GN refinement. 
Thus, in the following, we evaluate the dominant costs of the proposed DD estimation stages.

\vspace{-0.3cm}
\subsection{Complex Multiplication Counts}
In MU-MP, the construction of $\widetilde{\mathbf{R}}_a$ costs no CMs. 
The SVD of $\widetilde{\mathbf R}_{a,\mathrm l} \in \mathbb{C}^{M_{\rm p}N_{\rm p}\times M_{\rm c}(N_{\rm c}-1)}$ requires $2M_{\rm p}N_{\rm p}[M_{\rm c}(N_{\rm c}-1)]^2+2[M_{\rm c}(N_{\rm c}-1)]^3$  CMs when $M_{\rm p}N_{\rm p}\geq M_{\rm c}(N_{\rm c}-1)$ \cite{matrix_computation}.
For the Doppler estimation, the signal subspace projection of $\widetilde{\mathbf R}_{a,\mathrm r}$ in \eqref{eq:mp_right_pencil} demands $P_aM_{\rm p}N_{\rm p}M_{\rm c}(N_{\rm c}-1)+P_a^2M_{\rm c}(N_{\rm c}-1)$ CMs, followed by $P_a^3$ CMs for the reduced $P_a\times P_a$ eigenvalue problem associated with \eqref{eq:Doppler_reduced_MP}. 
For \(P_a\ll\min(M,N)\), constructing \(\widehat{\mathbf G}_a\) and recovering the delays through \eqref{eq:mp_delay_est} require approximately \(MNP_a+NP_a^2+P_a^3\) CMs. Hence, the total computational cost of MU-MP in the angular branch $a$ is $C_{\rm MP,a}\approx2M_{\rm p}N_{\rm p}[M_{\rm c}(N_{\rm c}-1)]^2+2[M_{\rm c}(N_{\rm c}-1)]^3+P_aM_{\rm p}N_{\rm p}M_{\rm c}(N_{\rm c}-1)+P_a^2M_{\rm c}(N_{\rm c}-1)+MNP_a+NP_a^2+2P_a^3$.
For $P_a\ll M_{\rm c}(N_{\rm c}-1)\leq M_{\rm p}N_{\rm p}$ and $MNP_a\ll M_{\rm p}N_{\rm p}[M_{\rm c}(N_{\rm c}-1)]^2$, the SVD dominates the MU-MP complexity.

In MU-W-MUSIC, the construction of the covariance matrix $\widehat{\mathbf C}_a\in\mathbb C^{M_{\rm w}N_{\rm w}\times M_{\rm w}N_{\rm w}}$ and its EVD together require approximately $(N-N_{\rm w}+1)(M_{\rm w}N_{\rm w})^2+(M_{\rm w}N_{\rm w})^3$ CMs. 
For Doppler estimation, evaluating $\mathbf D_a(z_{\kappa_a})$ in \eqref{eq:Doppler_null_spec} at $S$ samples on the unit circle approximately needs $SM_{\rm w}(M_{\rm w}N_{\rm w})^2$ CMs. Computing $\widehat{\mathbf f}_a$ by WLS and finding the roots of $\widehat J_{\kappa_a}$ in \eqref{eq:Doppler_polynomial_approx} requires approximately $(2G+1)^3$ and $G^3$ CMs, respectively.
For delay recovery, evaluating $\mathbf D_a(\widehat z_{\kappa_a,i'})$ for the $P_a$ delay polynomials in \eqref{eq:delay_polynomial} contributes approximately $P_aM_{\rm w}(M_{\rm w}N_{\rm w})^2$ CMs to the overall complexity. In MU-W-MUSIC, the total cost in the angular branch $a$ is thus, $C_{\rm WM,a}\approx(N-N_{\rm w}+1)N_{\rm w}^2M_{\rm w}^2+[N_{\rm w}^3+(S+P_a)N_{\rm w}^2]M_{\rm w}^3+(2G+1)^3+G^3$, as $S, G \sim \mathcal O(N)$, which is driven by the number of unit circle samples $S$. 
Table~\ref{tab:complexity_comparison} summarizes the computational load of the processing stages described above. 
The overall load for both techniques are obtained by summing over $P_{\rm A}$ angular branches as $C_{\rm MP} = \sum_{a=0}^{P_{\rm A}-1}C_{\rm MP,a}$ and $C_{\rm WM} = \sum_{a=0}^{P_{\rm A}-1}C_{\rm WM,a}$. 

\vspace{-0.2cm}
\subsection{Complexity Comparison}

Next, we compare $C_{{\rm MP},a}$ and $C_{{\rm WM},a}$ for one angular branch containing $P_a$ paths.
Based on the preceding discussion, $C_{{\rm MP},a}$ depends on $(M_{\rm p},N_{\rm p})$, while $C_{{\rm WM},a}$ depends on $(M_{\rm w},N_{\rm w})$ and the polynomial fitting parameters $G$ and $S$.
For fixed system dimensions $M$ and $N$, we select $G \sim \mathcal{O}(N)$ and $S = 2N$, with $S>2G+1$ distinct samples on the unit circle, to ensure unique WLS estimates of the coefficients in \eqref{eq:Doppler_polynomial_approx} \cite{og_w_r_music}. 
With $G$ and $S$ fixed, complexity comparison depends on the parameters of $(M_{\rm p},N_{\rm p})$ and $(M_{\rm w},N_{\rm w})$.
Here, $M_{\rm p}$ and $M_{\rm w}$ determine the frequency samples in each Hankel block and smoothing snapshot, respectively, defining their delay apertures; $N_{\rm p}$ and $N_{\rm w}$ count the consecutive slow-time samples, defining their Doppler apertures.

Let us fix $N_{\rm p}=N_{\rm w} \approx 0.3N$ so that both methods use the same Doppler aperture, and consider the delay aperture range as $M/2 \leq M_{\rm p},M_{\rm w} < M$ to balance computational cost and estimation accuracy \cite{mp1995og,optimal_subarray_size}. 
In MU-MP, when $M_{\rm p}N_{\rm p}\geq M_{\rm c}(N_{\rm c}-1)$, increasing $M_{\rm p}$ reduces $M_{\rm c}=M-M_{\rm p}+1$ and lowers the SVD cost. 
In MU-W-MUSIC, increasing $M_{\rm w}$ enlarges the sample covariance matrix $\widehat{\mathbf C}_a$ and increases its construction and EVD costs. 
Therefore, within the delay aperture range, $M_{\rm p} \approx 0.9M$ and $M_{\rm w}=M/2$ lead to the minimum CM count for MU-MP and MU-W-MUSIC, respectively.
Substituting these selections into the dominant cost expressions gives $C_{\rm MP,a}\approx3\times10^{-3}(MN)^3$ and $C_{\rm WM,a}\approx10^{-3}[16M^2N^3+3.4(MN)^3 +12(S+P_a)M^3N^2]$.
With the selected $G=\mathcal O(N)$ and $S=2N$, and for $P_a\ll N$, retaining the terms proportional to $(MN)^3$ gives $C_{{\rm WM},a}\approx2.7\times10^{-2}(MN)^3$, approximately an order of magnitude higher than $C_{{\rm MP},a}$.

%% file: sections/results_proposed.tex
\begin{figure}
    \centering
    \includegraphics[width=0.8\linewidth]{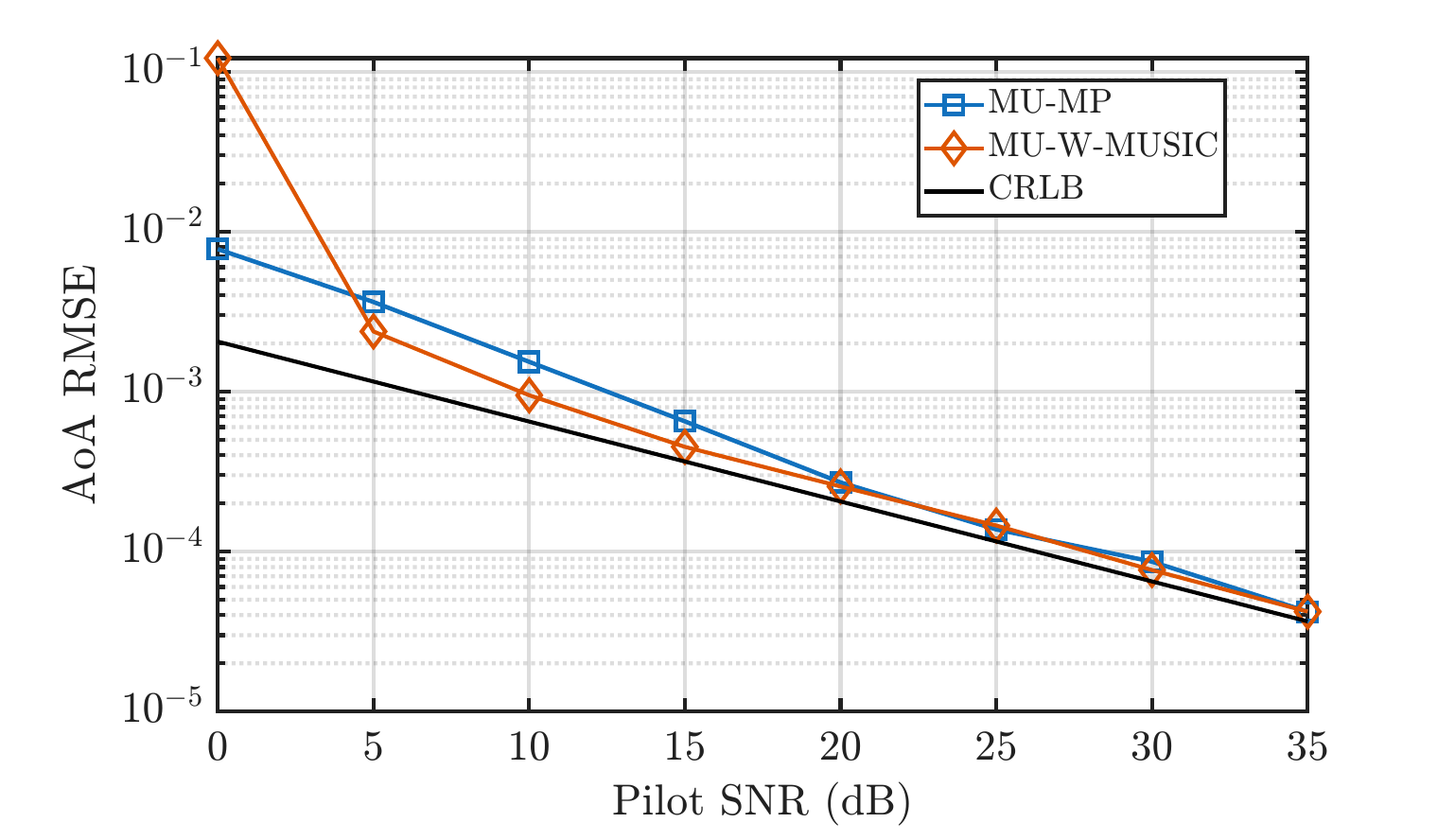}
    \caption{AoA RMSE versus pilot SNR.}
    \label{fig:results_proposed_aoa}
    \vspace{-0.6cm}
\end{figure}
\begin{figure*}[t]
\vspace{-3pt}
    \centering
    \begin{minipage}[t]{0.32\textwidth}
        \centering
        \includegraphics[width=\linewidth]{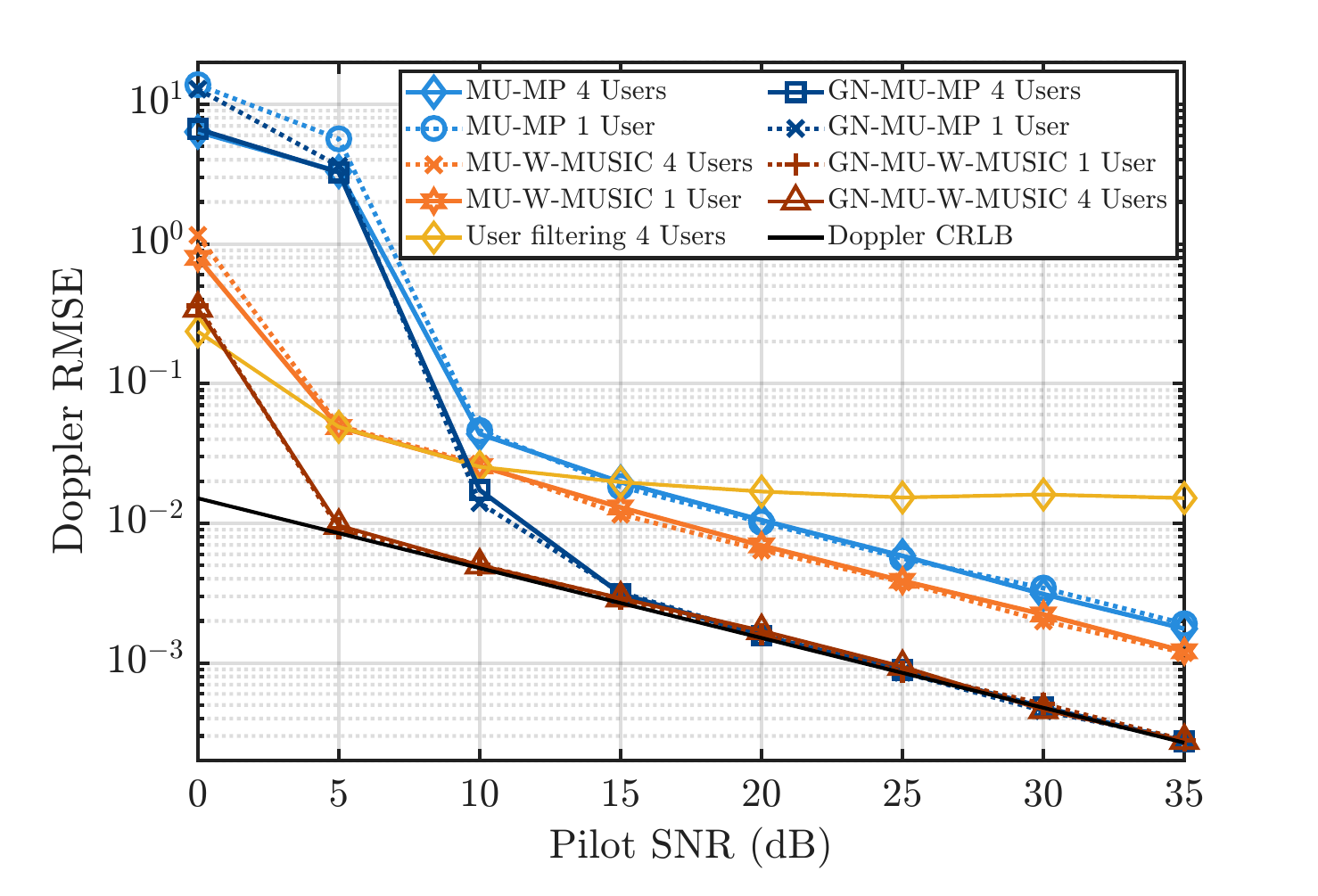}\par
        {\footnotesize (a) Doppler RMSE vs. pilot SNR}
    \end{minipage}\hfill
    \begin{minipage}[t]{0.32\textwidth}
        \centering
        \includegraphics[width=\linewidth]{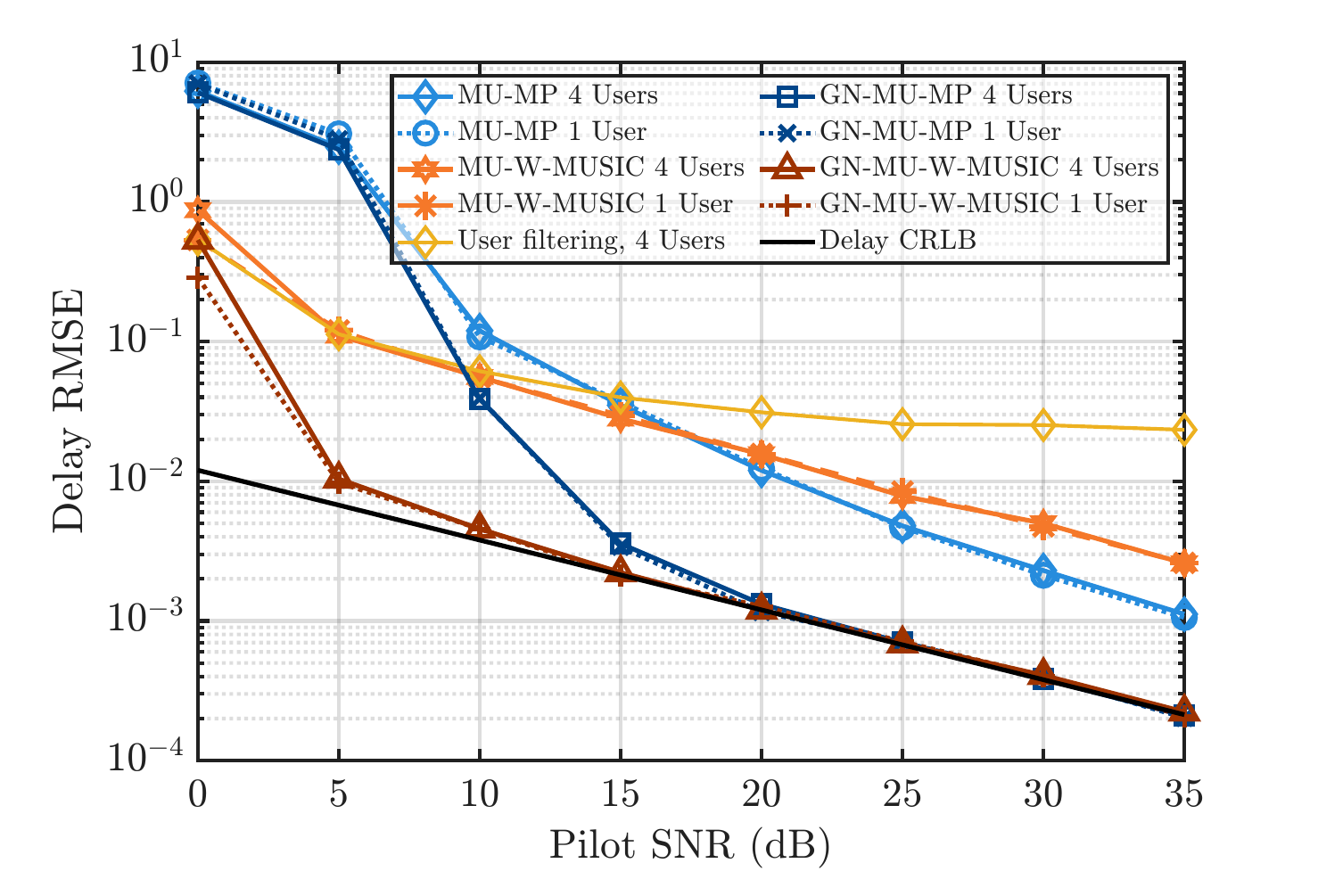}\par
        {\footnotesize (b) Delay RMSE vs. pilot SNR}
    \end{minipage}\hfill
    \begin{minipage}[t]{0.32\textwidth}
        \centering
        \includegraphics[width=\linewidth]{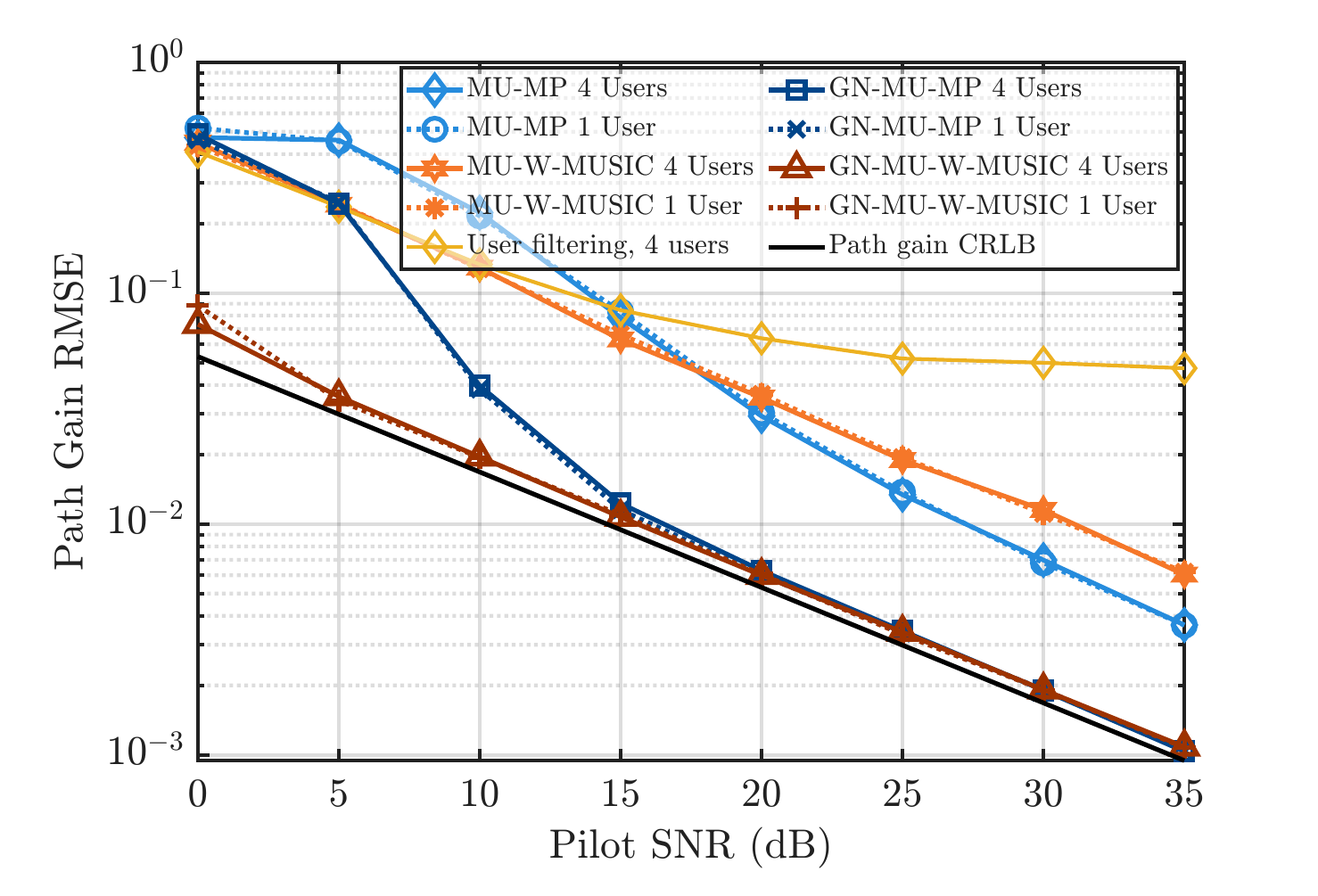}\par
        {\footnotesize (c) Effective path gain RMSE vs. pilot SNR}
    \end{minipage}
    \caption{Parameter estimation errors versus pilot SNR for $Q=1$ and $4$, before and after GN refinement.}
    \vspace{-9pt}
    \label{fig:results_proposed_snr}
    \makeatletter
    {\edef\@currentlabel{\thefigure a}\label{fig:results_proposed_doppler}}
    {\edef\@currentlabel{\thefigure b}\label{fig:results_proposed_delay}}
    {\edef\@currentlabel{\thefigure c}\label{fig:results_proposed_gain}}
    \makeatother
\end{figure*}
\begin{figure*}[t]
\vspace{-3pt}
    \centering
    \begin{minipage}[t]{0.32\textwidth}
        \centering
        \includegraphics[width=\linewidth]{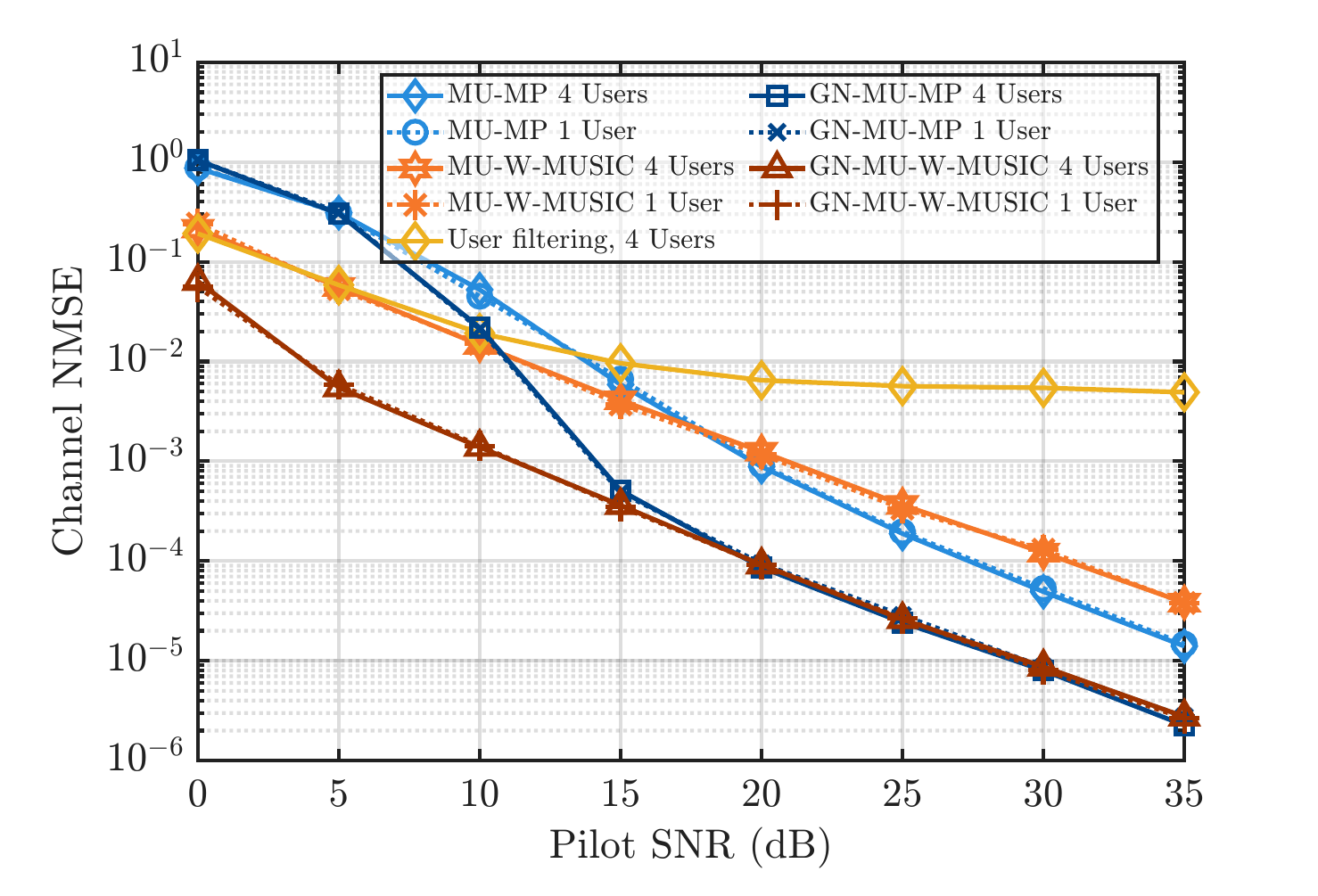}\par
        {\footnotesize (a) Channel NMSE vs. pilot SNR}
    \end{minipage}\hfill
    \begin{minipage}[t]{0.32\textwidth}
        \centering
        \includegraphics[width=\linewidth]{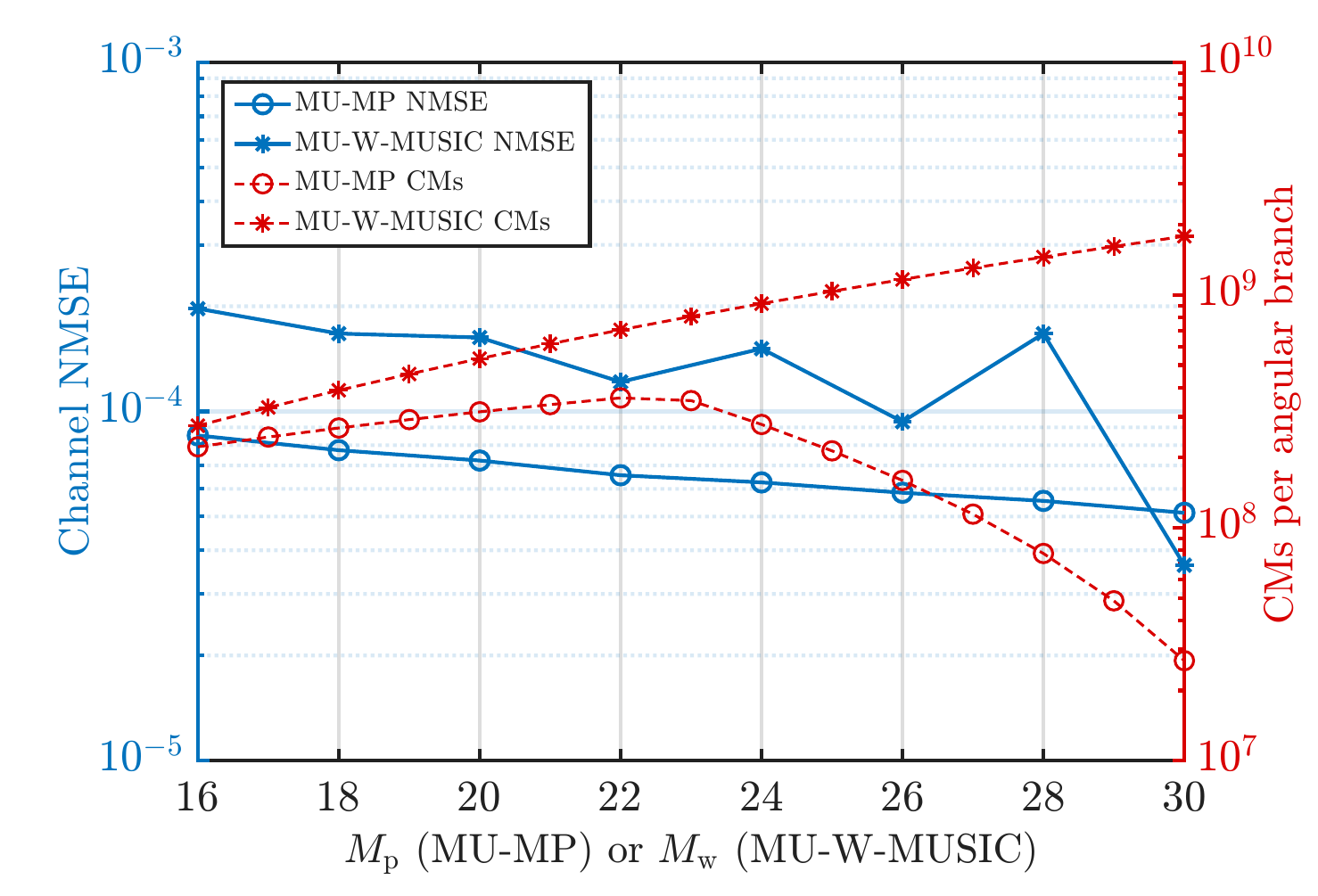}\par
        {\footnotesize (b) Channel NMSE and complexity vs. $M_{\rm p}$ / $M_{\rm w}$}
    \end{minipage}\hfill
    \begin{minipage}[t]{0.32\textwidth}
        \centering
        \includegraphics[width=\linewidth]{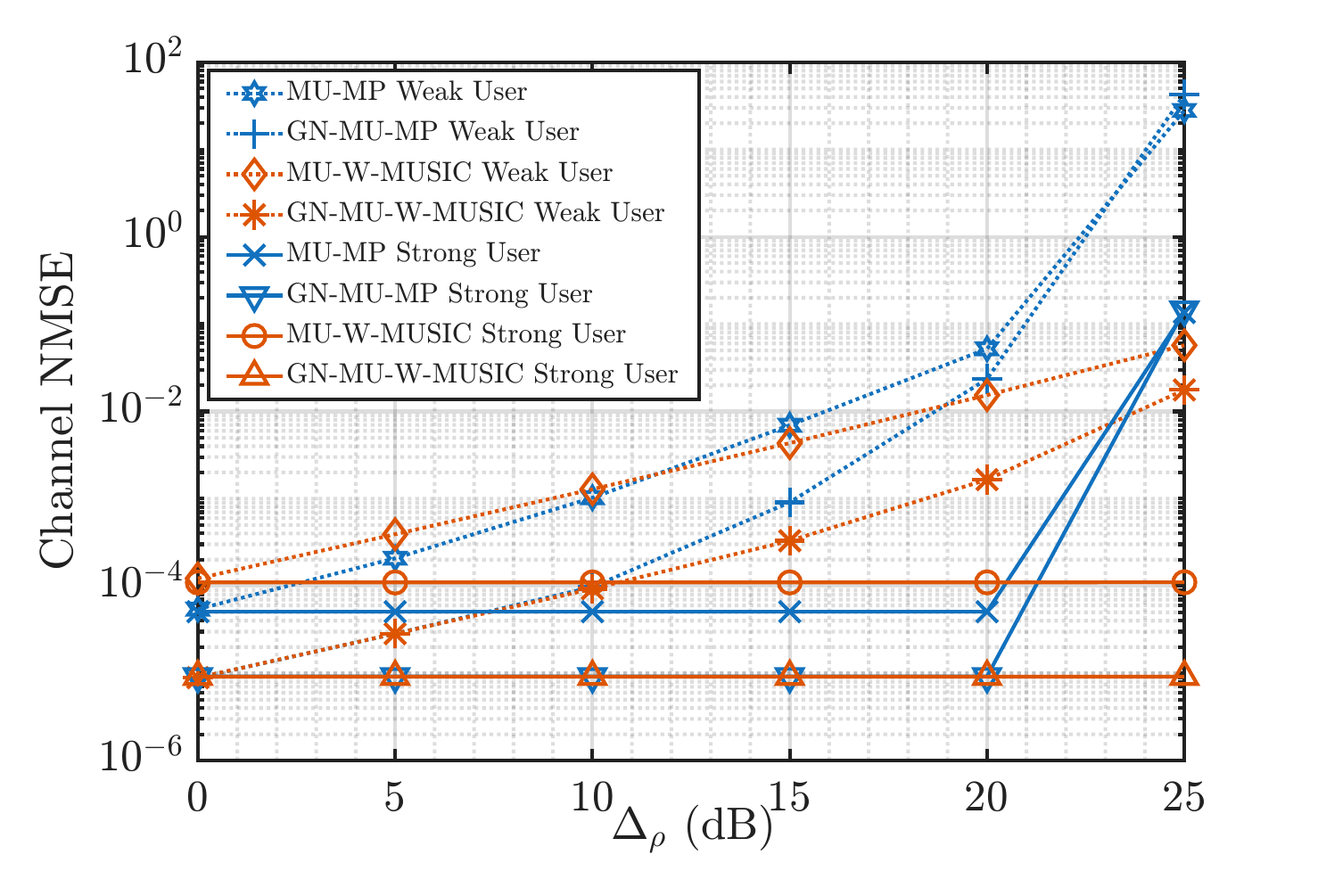}\par
        {\footnotesize (c)  Channel NMSE with imperfect power control}
    \end{minipage}
    \caption{Channel NMSE versus (a) pilot SNR, (b) $M_{\rm p}$ for MU-MP and $M_{\rm w}$ for MU-W-MUSIC at $30$ dB pilot SNR and (c) $\Delta_\rho$ with strong-user pilot SNR fixed at $30$ dB. Panel (b) also shows DD CMs.}
    \vspace{-9pt}
    \label{fig:results_proposed_nmse}
    \makeatletter
    {\edef\@currentlabel{\thefigure a}\label{fig:results_proposed_channel}}
    {\edef\@currentlabel{\thefigure b}\label{fig:results_apertures}}
    {\edef\@currentlabel{\thefigure c}\label{fig:ipc_comparison}}
    \makeatother
\end{figure*}
We consider a MIMO-OTFS uplink scenario with $Q\!=\!4$ synchronized users, $N_{\rm r}\!\!=\!\!N_{\rm t}\!\!=\!\!16$, $M\!=\!32$ and $N\!=\!64$. We set the normalized delay and Doppler spread to $\ell_{\max}=4$ and $\kappa_{\max}=6$, respectively, and consider the delay and Doppler shifts with both integer and fractional parts. The users deploy MU-PCP for channel estimation with $M_{\rm zc}=5$, $M_{\rm cp}\!=\!4$ and $M_{\rm pcp}\!=\!9$.
For each user, we set the pilot-to-data power ratio (PDR) to $40$~dB. The number of angular branches and their corresponding angles are randomly generated from uniform distribution, with $P_{\rm A}\!\sim\!\mathcal U\{4,5,6\}$ and $\phi_a\sim\mathcal U[-\pi/2,\pi/2]$, respectively. In branch $a$, we randomly select $P_{q,a}\sim\mathcal U\{3,4,5\}$, with all corresponding paths assigned the common AoA $\phi_a$, representing either a truly shared arrival direction or an unresolved angular cluster. The path parameters are generated independently as $\ell_{i,q}\sim\mathcal U[0,\ell_{\max}]$, $\kappa_{i,q}\sim\mathcal U[-\kappa_{\max},\kappa_{\max}]$ and $h_{i,q}\sim\mathcal{CN}(0,1)$. Following the complexity analysis in Section~\ref{sec:complexity}, we set $N_{\rm p}=N_{\rm w}=20$, $M_{\rm p}=30$, $M_{\rm w}=16$, $G=51$ and $Q_{\rm s}=128$ for MU-MP and MU-W-MUSIC.

We evaluate estimation performance of the parameter $\theta\in\{\ell,\kappa,h\}$ based on the root-mean-square error (RMSE), defined as $\operatorname{RMSE}_{\theta}\!=\!\sqrt{{1}/{Q}\sum_{q=0}^{Q-1}{1}/{P_q}\sum_{i=0}^{P_q-1}\!|\theta_{i,q}\!-\!\widehat{\theta}_{i,q}|^2}$.
For AoA, the RMSE is evaluated over the distinct angular branches as $\operatorname{RMSE}_{\phi}\!\!=\!\!\sqrt{{1}/{P_{\rm A}} \sum_{a=0}^{P_{\rm A}-1}\!|\phi_a\!-\!\widehat{\phi}_a|^2}$.
The estimates $\widehat{\kappa}_{i,q}$ are matched to true $\kappa_{i,q}$ by selecting
the permutation that minimizes
$\sum_{i=0}^{P_q-1}|\kappa_{i,q}-\widehat{\kappa}_{i,q}|^2$,
which also identifies the corresponding
$(\widehat{\ell}_{i,q},\widehat{\phi}_a,
\widehat{h}_{i,q})$ through their pairing
with $\widehat{\kappa}_{i,q}$.
We reconstruct $\widehat{\mathbf H}_{q,a}^{\rm DT}$ using the estimated parameters in \eqref{eq:effective_user_dt_channel}, with $\boldsymbol\Delta$ from \eqref{eq:doppler_steering_vec}
in place of $\widetilde{\boldsymbol\Delta}$.
We evaluate the overall channel reconstruction performance using the normalized mean square error (NMSE), defined as
$\operatorname{NMSE}_{\mathbf{H}_{\rm DT}}=\frac{1}{Q}\sum_{q=0}^{Q-1}
\frac{\sum_{a=0}^{P_{\rm A}-1}
\|\mathbf H_{q,a}^{\rm DT}-\widehat{\mathbf H}_{q,a}^{\rm DT}\|_{\rm F}^2}
{\sum_{a=0}^{P_{\rm A}-1}\|\mathbf H_{q,a}^{\rm DT}\|_{\rm F}^2}$. 
In our analysis, we initially assume perfect power control among users and known $P_{\rm A}$ and $P_a$.
We then investigate imperfect power control and use established methods to estimate $P_{\rm A}$ and $P_a$ \cite{mdl_path_detection,mp_svd}, assessing how each affects our proposed methods.

\begin{figure*}[t]
\vspace{-3pt}
    \centering
    \begin{minipage}[t]{0.32\textwidth}
        \centering
        \includegraphics[width=\linewidth]{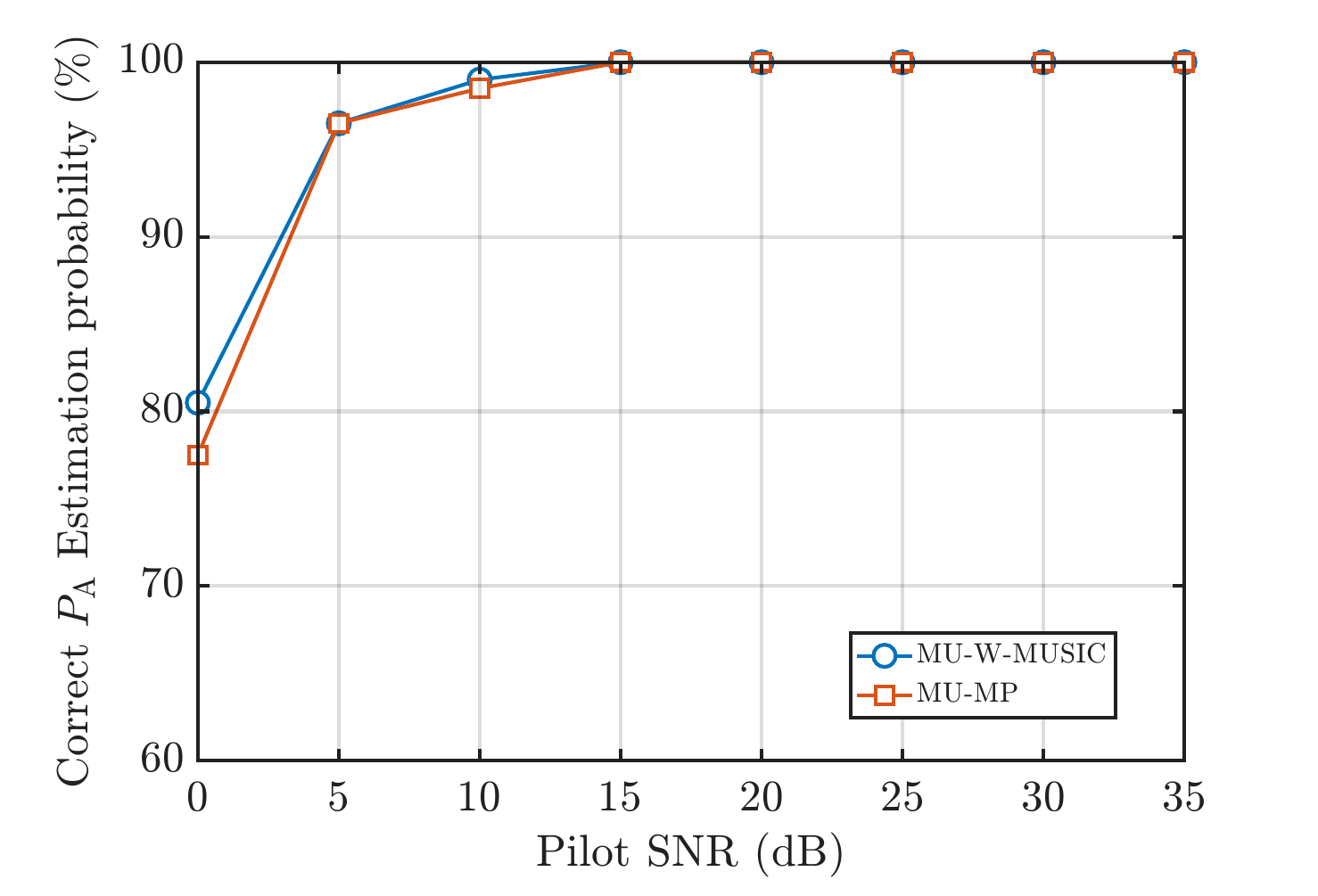}\par
        {\footnotesize (a) $P_{\rm A}$ detection rate}
    \end{minipage}
    \hfill
    \begin{minipage}[t]{0.32\textwidth}
        \centering
        \includegraphics[width=\linewidth]{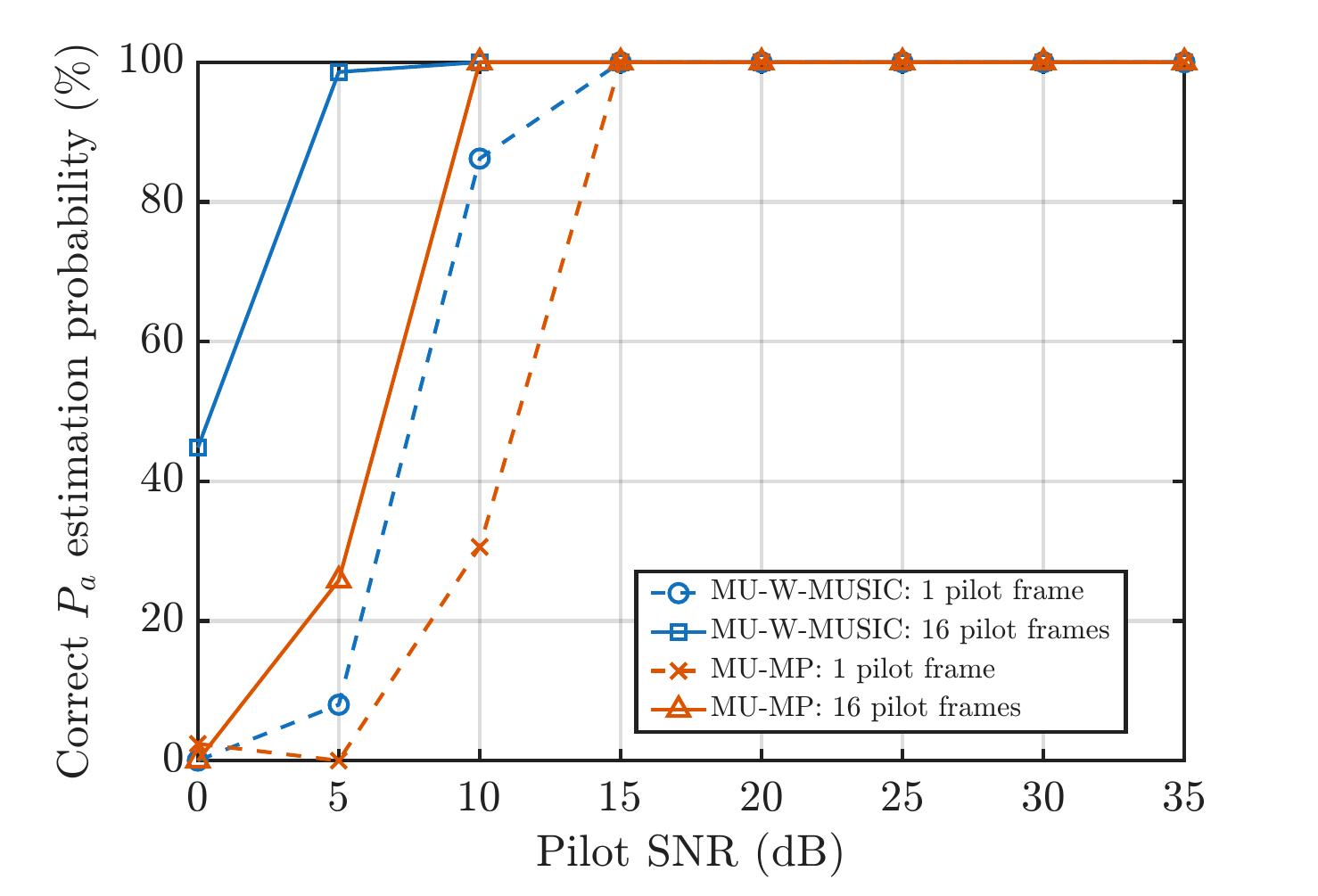}\par
        {\footnotesize (b) $P_a$ detection rate}
    \end{minipage}
    \hfill
    \begin{minipage}[t]{0.32\textwidth}
        \centering
        \includegraphics[width=\linewidth]{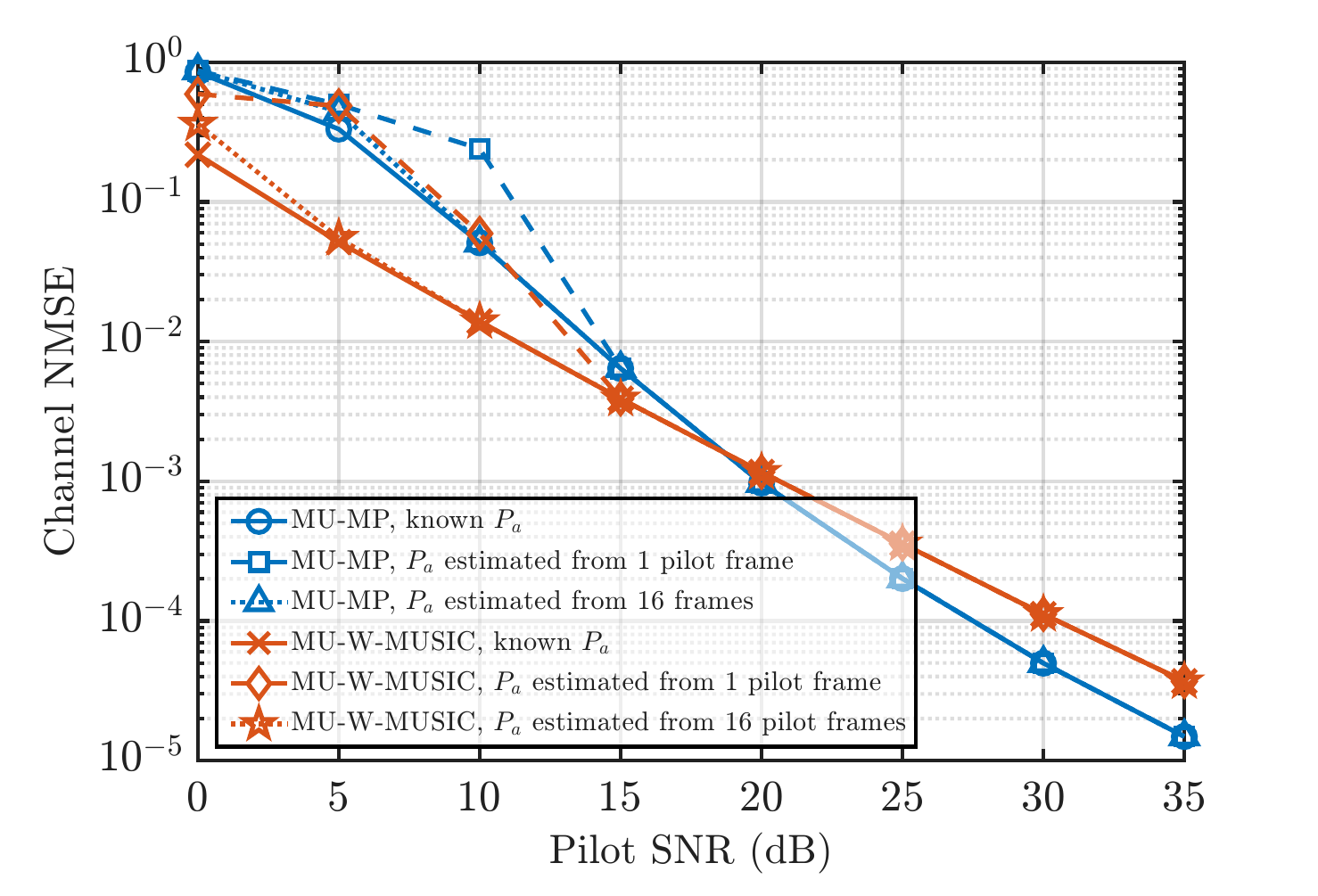}\par
        {\footnotesize (c) Channel NMSE with estimated $P_{\rm A}$, $P_a$}
    \end{minipage}
    \caption{Path detection probabilities and channel NMSE with estimated $P_{\rm A}$, $P_a$.}
    \label{fig:path_detection}
    \makeatletter
    {\edef\@currentlabel{\thefigure a}\label{fig:path_detection_aoa}}
    {\edef\@currentlabel{\thefigure b}\label{fig:path_detection_dd}}
    {\edef\@currentlabel{\thefigure c}\label{fig:path_count_nmse}}
    \makeatother
    \vspace{-0.3cm}
\end{figure*}
We first evaluate the AoA estimation performance in Fig.~\ref{fig:results_proposed_aoa}. 
With $NM_{\rm pcp}$ temporal snapshots available, RMSEs of both proposed methods approach the CRLB as SNR increases. 
As explained in Sections~\ref{sec:proposed_mu_estimation} and~\ref{sec:mu_w_music}, we separate the received signal into angular branches using the estimated AoAs. 

In Figs.~\ref{fig:results_proposed_snr} and~\ref{fig:results_proposed_channel}, we compare the RMSE performance of the Doppler, delay and effective gain estimates together with the NMSE performance of the reconstructed channel versus pilot SNR for MU-MP and MU-W-MUSIC.
We also analyze the performance of the GN-refined estimates, labeled GN-MU-MP and GN-MU-W-MUSIC in these figures.
Before GN refinement, MU-MP exhibits performance loss in low-SNR while MU-W-MUSIC benefits from covariance averaging and is less sensitive to noise at low SNRs \cite{mp_root_music_aoa, mp1995og}. 
In MU-W-MUSIC, errors in the approximated Doppler polynomial coefficients in \eqref{eq:Doppler_polynomial_approx} affect the roots used to construct the delay polynomial in \eqref{eq:delay_polynomial}. This results in a slight estimation performance degradation compared to MU-MP at higher SNRs. 
Hence, the RMSE and NMSE curves in Figs.~\ref{fig:results_proposed_delay}, \ref{fig:results_proposed_gain} and~\ref{fig:results_proposed_channel} show a crossover at SNR of around $17$~dB, above which MU-MP outperforms MU-W-MUSIC.
As shown in Fig.~\ref{fig:results_apertures}, increasing $M_{\rm w}$ and $M_{\rm p}$ can marginally improve the channel estimation performance of MU-W-MUSIC at high SNRs. However, the NMSE may fluctuate as the polynomial approximation error varies with $M_{\rm w}$. Furthermore, as determined by the complexity expressions in Section~\ref{sec:complexity} and illustrated in Fig.~\ref{fig:results_apertures}, the number of CMs increases with $M_{\rm w}$.
As shown in Fig.~\ref{fig:results_apertures}, increasing $M_{\rm w}$ from $16$ to $30$ provides only a marginal improvement in MU-W-MUSIC's channel NMSE but increases its DD CM count by a factor of approximately $6.5$.
We therefore select $M_{\rm p}=30$ and $M_{\rm w}=16$, which give the lowest respective CM counts over the operational range.
At these settings, MU-MP requires approximately $2.69\times10^7$ DD CMs compared with $2.75\times10^8$ for MU-W-MUSIC, a reduction by a factor of approximately $10.2$.
 
As mentioned in Section~\ref{sec:mu_w_music}, one may think of separating users' pilots by filtering method in \cite{mu_pcp} and applying single-user channel estimation techniques.
However, filtering discards the useful channel information contained in the leakage and degrades the estimation performance, as shown in Figs.~\ref{fig:results_proposed_snr} and~\ref{fig:results_proposed_channel}.
The results in Figs.~\ref{fig:results_proposed_doppler}-\ref{fig:results_proposed_gain} and~\ref{fig:results_proposed_channel} show that MU-MP and MU-W-MUSIC achieve the same performance in single- and multiuser scenarios.
This confirms that they are robust to multiuser interference due to the leakage between the users' pilots along the Doppler dimension.
Our results also show that both methods reach CRLB after the GN refinement at moderate-to-high SNRs.

In our analysis so far, we assume perfect power control among users.
To assess the performance of MU-MP and MU-W-MUSIC under imperfect power control, we consider $Q=2$, with a strong and a weak user.
We fix the strong user's pilot SNR at $30$~dB and set its normalize received power as $\rho_{\rm strong}=1$.
We denote the weak user's received power relative to the strong user by $\rho_{\rm weak}$ and measure their received power difference as $\Delta_\rho=10\log_{10}(\rho_{\rm strong}/\rho_{\rm weak})$~dB.
Our results in Fig.~\ref{fig:ipc_comparison} show that, as $\Delta_\rho$ increases from $0$ to $20$~dB, the weak user's channel NMSE gradually increases while the strong user's remains stable.
At $\Delta_\rho=25$~dB, MU-MP's channel NMSE increases sharply for both users, while MU-W-MUSIC retains its accuracy for the strong user.
In MU-MP, weak components become difficult to distinguish from noise, and inverting small retained singular values in \eqref{eq:Doppler_reduced_MP} can amplify noise.
Because both users' parameters are recovered from the same matrix pencil, the resulting errors also affect the strong user and limit the effectiveness of GN refinement.
In MU-W-MUSIC, covariance averaging through spatial smoothing alleviates the effect of noise, and the noise subspace projection in \eqref{eq:Doppler_null_spec} avoids the singular value inversion used by MU-MP.
These results confirm the previously observed robustness of MU-W-MUSIC to noise and further show that it is less sensitive to imperfect power control.

We now estimate $P_{\rm A}$ and $P_a$, which we assumed known in the preceding results, using established methods such as the minimum description length (MDL) criterion to identify the signal subspace dimension \cite{mdl_path_detection, mp_svd}.
For MU-MP, the MDL criterion estimates $P_{\rm A}$ and $P_a$ from the singular values of $\breve{\mathbf R}_{{\rm S},{\rm l}}$ and $\widetilde{\mathbf R}_{a,{\rm l}}$, respectively.
For MU-W-MUSIC, it uses the eigenvalues of $\overline{\mathbf C}$ and $\widehat{\mathbf C}_a$ to estimate the corresponding values.
Figs.~\ref{fig:path_detection_aoa} and~\ref{fig:path_detection_dd} show the probability of correctly estimating $P_{\rm A}$ and $P_a$ among 1000 independent trials.
Our results in Figs.~\ref{fig:path_detection_aoa} and~\ref{fig:path_detection_dd} show that MDL can provide nearly $100\%$ estimation accuracy of $P_{\rm A}$ and $P_a$ for both methods at moderate-to-high SNRs.
With $NM_{\rm pcp}$ snapshots, detection of $P_{\rm A}$ is more reliable at low SNR than detection of $P_a$ from one pilot frame, but additional pilot frames improve the latter.
In Fig.~\ref{fig:path_count_nmse}, we use the estimated $P_{\rm A}$ and compare the channel NMSE with $P_a$ known or estimated from different numbers of pilot frames.
For pilot SNRs of above $15$~dB, the curves with estimated $P_a$ align with those using known $P_a$ for each method.

Taken together, our results show that MU-MP reduces the CMs required for DD estimation by an order of magnitude compared with MU-W-MUSIC.
GN refinement brings both methods close to the parameter CRLBs from SNR level over $15$ dB.
MU-W-MUSIC demonstrates less sensitivity to noise and imperfect power control, illustrating the tradeoff between computational cost and interference robustness.
We also confirm that even when $P_{\rm A}$ and $P_a$ are unknown, we can reliably estimate them.

%% file: sections/conclusion.tex
In this paper, we developed a unified multidimensional channel parameter estimation framework for multiuser MIMO-OTFS based on MU-PCP, advancing toward the grid-independent regime.
Our framework exploits the separable spatial and temporal structure of the received MU-PCP signal and enables joint multiuser channel parameter estimation without the need for users' signal separation. 
Using this framework, we proposed a fully grid-independent MU-MP method for low-complexity joint angular and DD parameter estimation.
Base on the same structure, we generalized W-MUSIC from the single-user, single-antenna case to multiuser MIMO-OTFS, i.~e., MU-W-MUSIC.
Both methods preserve parameter pairing and use the MU-PCP Doppler allocation for user association, after which LS recovers the channel path gains.
Simulations show that both methods approach the derived CRLBs after GN refinement at moderate-to-high SNRs and maintain reliable performance when the numbers of angular branches and paths are unknown. 
Our analysis shows the tradeoff between complexity and interference sensitivity of the two methods. In particular, MU-MP requires an order of magnitude fewer CMs than MU-W-MUSIC, while the latter has a greater robustness to noise and imperfect power control.
Several promising directions remain for our future work. 
Since DD parameters vary gradually across frames, tracking their changes can reduce estimation overhead in high-mobility scenarios.
In addition, our proposed techniques could support collaborative estimation of direction, range and velocity across users, making it a strong candidate for ISAC applications.